\documentclass[acmsmall,screen,nonacm]{acmart}
\AtBeginDocument{%
  }

\usepackage{algorithm}
\usepackage{algpseudocode}
\usepackage{amsmath}
\usepackage{amssymb}
\usepackage{amsthm}
\usepackage{array}
\usepackage{caption}
\usepackage{float}
\usepackage{graphicx}
\usepackage{listings}
\usepackage{listings-rust}
\usepackage{makecell}
\usepackage{mathbbol}
\usepackage{mathrsfs}
\usepackage{mathtools}
\usepackage{semantic}
\usepackage{stmaryrd}
\usepackage{subcaption}
\usepackage{tikz}
\usepackage{wrapfig}
\usepackage[dvipsnames]{xcolor}
\usepackage{zi4}
\usepackage{enumitem}
\usetikzlibrary{quotes, graphs, positioning}
\theoremstyle{remark}

\definecolor{backcolour}{rgb}{1.0,1.0,1.0}
\definecolor{keyword}{rgb}{0.25, 0.2, 0.9}
\colorlet{location}{red}
\colorlet{sval}{blue}

\setlist{leftmargin=*, topsep=0.5em, itemsep=0pt, parsep=0pt}

\newcommand{\upperdomainname}{Constrained Symbolic Values}
\newcommand{\domainname}{constrained symbolic values}
\newcommand{\entry}{\ensuremath{\text{Entry}}}
\newcommand{\assign}{\ensuremath{\text{Assign}}}
\newcommand{\guard}{\ensuremath{\text{Guard}}}
\newcommand{\join}{\ensuremath{\text{Join}}}
\newcommand{\pvars}{\ensuremath{\mathbb{X}}}
\newcommand{\pexprs}{\ensuremath{\mathbb{E}}}
\newcommand{\svals}{\ensuremath{\mathbb{V}}}
\newcommand{\svars}{\ensuremath{\mathbb{X}^\#}}
\newcommand{\scons}{\ensuremath{\Phi}}
\newcommand{\model}{\ensuremath{\Gamma}}
\renewcommand{\models}{\ensuremath{\mathbb{\Gamma}}}
\newcommand{\cvals}{\ensuremath{\mathbb{C}}}
\newcommand{\denote}[1]{\ensuremath{\llbracket #1 \rrbracket}}
\newcommand{\locs}{\ensuremath{\mathbb{L}}}
\newcommand{\states}{\ensuremath{\mathbb{S}}}
\newcommand{\flowdomain}{\ensuremath{\locs \rightarrow \Sigma^\#_\bot}}
\newcommand{\absentry}{\ensuremath{\text{Entry}^\#}}
\newcommand{\absassign}{\ensuremath{\text{Assign}^\#}}
\newcommand{\absguard}{\ensuremath{\text{Guard}^\#}}
\newcommand{\absjoin}{\ensuremath{\text{Join}^\#}}
\newcommand{\transfer}{\ensuremath{\mathcal{F}}}
\newcommand{\abstransfer}{\ensuremath{\mathcal{F}^\#}}
\newcommand{\eqsat}{\ensuremath{\mathcal{E}^\#}}
\newcommand{\ecdomain}{\ensuremath{\mathbb{A}}}
\newcommand{\subst}{\ensuremath{\text{subst}}}
\newcommand{\entails}{\ensuremath{\vDash}}
\newcommand{\derives}{\ensuremath{\vdash}}

\newcommand{\loc}[1]{\ensuremath{l_{\textcolor{location}{#1}}}}
\newcommand{\sval}[1]{\ensuremath{v_{\textcolor{sval}{{#1}}}}}
\newcommand{\svar}[2]{\ensuremath{#1_{\textcolor{location}{{#2}}}}}
\newcommand{\derived}[1]{{\colorbox{gray!20}{\ensuremath{\vphantom{[]}#1}}}}
\newcommand{\lfp}{\ensuremath{\text{lfp}}}

\newcommand{\concretedomain}{\ensuremath{\locs\times\Sigma}}
\newcommand{\domdomain}{\ensuremath{\locs\rightarrow\mathcal{P}(\locs)}}

\lstdefinestyle{mystyle}{
    backgroundcolor=\color{backcolour},   
    commentstyle=\color{gray},
    keywordstyle=\color{keyword},
    basicstyle=\ttfamily\small,
    breakatwhitespace=false,         
    breaklines=true,                 
    captionpos=b,                    
    keepspaces=true,                 
    numbers=left,                    
    numbersep=5pt,                  
    showspaces=false,                
    showstringspaces=false,
    showtabs=false,                  
    tabsize=2
}

\newcolumntype{x}[1]{>{\centering\arraybackslash\hspace{0pt}}p{#1}}

\begin{document}
\title{Equality Saturation as an Abstract Interpretation}
\author{Russel Arbore}
\email{russel@berkeley.edu}
\orcid{0009-0003-8700-0846}
\affiliation{%
  \institution{University of California, Berkeley}
  \city{Berkeley}
  \state{California}
  \country{USA}
}
\author{Alvin Cheung}
\email{akcheung@cs.berkeley.edu}
\orcid{0000-0001-6261-6263}
\affiliation{%
  \institution{University of California, Berkeley}
  \city{Berkeley}
  \state{California}
  \country{USA}
}
\author{Max Willsey}
\email{mwillsey@berkeley.edu}
\orcid{0000-0001-8066-4218}
\affiliation{%
  \institution{University of California, Berkeley}
  \city{Berkeley}
  \state{California}
  \country{USA}
}

\begin{abstract}
Equality saturation is typically described as a technique for exploring program transformations without destructive edits, allowing the simultaneous exploration of many rewriting paths. This perspective is adequate for describing optimizers over term languages, but struggles to encompass important extensions, such as representing contextual rewrites or reasoning about programs with control flow. We instead propose to view equality saturation as an abstract interpretation, where the abstract domain represents variables as symbolic values conforming to a conjunction of equality constraints, and rewriting constitutes a local decreasing iteration that adds new equalities into the conjunction. This perspective affords a natural description of a flow-sensitive equality saturation and applies to programs with unstructured control flow. Standard abstract domains can be combined with equality saturation---we show that e-class analysis, a previously proposed analysis framework for e-graphs, constitutes adding analysis constraints over symbolic values into our domain. We describe how our abstract domain can be efficiently represented using versioned e-graphs. We implement equality saturation as an abstract interpretation in a prototype tool---we demonstrate its analysis capabilities on example programs and its efficiency due to a formulation of relational versioned equality saturation.
\end{abstract}

\maketitle

\section{Introduction}

Equality saturation~\cite{e_peg} is a technique for optimizing programs in term languages using the e-graph data structure~\cite{nelson1980} from program verification. Recent work~\cite{egg} has resulted in interest in many domains, including numerics \cite{herbie, symbolic_regression, megalibm, chassis}, tensor and relational algebra \cite{mcts_tensor, viaduct_he, spores, tensat, felix}, hardware \cite{rover_hw, churchroad, assume, semantic_e_graphs, fungible_memories}, quantum \cite{eqsat_quantum}, physical design \cite{carpentry, cad}, code generation \cite{diospyros, misaal}, and general software optimization \cite{e_peg, dialegg, 2026-oopsla-eggcc, julia_eqsat, cranelift}. However, despite equality saturation being originally proposed for program optimization \cite{e_peg}, general purpose software compilers have by-and-large not adopted equality saturation. The only production compiler for general software that we are aware of that uses equality saturation is Cranelift \cite{cranelift}, which uses it in a limited capacity. 

Equality saturation is well suited for reasoning about data flow, but general software compilers have many concerns other than data flow: branches, loops, function abstraction and calling, flow and path sensitive reasoning, binders, substitution, and effects are concepts that are not native to e-graphs or equality saturation. Many prior works extend e-graphs with the ability to reason about these concepts: Peggy represents branches and loops as cyclic terms \cite{e_peg}, slotted and lifting e-graphs add first-class binders \cite{slotted, lifting}, EGGCC uses an effect-safe extraction algorithm to allow rewrites involving effects \cite{2026-oopsla-eggcc}, and several prior works explore adding conditional or contextual reasoning into e-graphs \cite{rover_hw, contextual_eqsat, colored_egraphs, easter_egg, versioned_e_graphs}. These works require encoding the entire program (including control flow, effects, etc.) into an e-graph.

In this work, we explore a different approach, where analysis is driven by an abstract interpreter whose domain is an e-graph that data flow is evaluated into.
We are inspired by recent work in ``compiling with abstract interpretation'' \cite{compiling_with_ai, ssa_translation_ai}, where a program is compiled by interpreting it into a symbolic domain and opaque recursion variables are used to abstract binders and loops. The elements of this domain (which we call \emph{symbolic values}) are much easier for an e-graph to work with because they are just expressions. The interpretation of a program into symbolic values corresponds to static single assignment (SSA) translation \cite{ssa_translation_ai} and these symbolic values can be reasoned about with value numbering techniques \cite{gvn, scc_gvn, hash-gvn, gvn_rc, sccp}. From this perspective, equality saturation is just a more aggressive value numbering technique. This is how Cranelift incorporates equality saturation \cite{aegraphs, aegraphs_2026}, but Cranelift does not formalize equality saturation as an abstract interpretation. This perhaps contributes to the fact that Cranelift does not combine equality saturation with other analyses, nor does it perform optimistic or flow-sensitive reasoning.

We propose the \emph{\domainname{}} (CSV) domain, which combines ideas from the symbolic expression domain, which performs SSA translation \cite{ssa_translation_ai}, and the congruence closure domain, which records equalities over symbolic values \cite{alien_expressions}. The abstract transfer function corresponds to SSA translation and equality saturation corresponds to a local decreasing iteration \cite{granger_product} (sometimes called abstract reduction \cite{cousot2021principles}). CSV can be made flow-sensitive, just like most abstract domains, so it can be applied to programs with unstructured control flow and it can represent flow-dependent equalities. We also show that our domain can be combined with abstract interpretation based e-class analyses, which are a previously proposed kind of analysis for equality saturation \cite{egg, egraphs_plus_ai}.

The flow sensitive CSV domain can be naively implemented by creating a fresh e-graph at every program point, but this is very wasteful since we expect adjacent points to have similar e-graphs. We show that these e-graphs obey an implication order given by the dominance relation among program points: if a constraint over symbolic values is sound at program point A, and A dominates program point B, then the constraint is sound at B. Since the dominance relation forms a hierarchy, we can use a single versioned e-graph \cite{versioned_e_graphs} to represent our flow-sensitive abstraction, where each version corresponds to a program point and the version hierarchy is dominance. 

We implement a prototype of equality saturation as an abstract interpretation that operates over a simple imperative input language. We describe implementation strategies that make the tool efficient, such as performing relational e-matching \cite{relational_e_matching} on versioned e-graphs and making versioned equality saturation incremental, neither of which have been achieved previously. 

In summary, our contributions are as follows:

\begin{itemize}
    \item We propose the \emph{\domainname{}} (CSV) domain that combines SSA translation and finding equalities between symbolic values. Equality saturation, consisting of rewriting and e-class analysis, can be described as a local decreasing iteration on this domain (\autoref{sec:constrained_symbolic_values}).
    \item We show that constraints in the CSV domain are \emph{dominator-closed}---that is, constraints discovered at dominating program points always hold at dominated points. This allows us to implement flow-sensitive equality saturation analysis efficiently using versioned e-graphs (\autoref{sec:flow_sensitive}).
    \item We describe an implementation of equality saturation as an abstract interpretation---the design of our relational and versioned e-graph is guided by its use in an abstract interpreter (\autoref{sec:implementation}).
    \item We evaluate our prototype on example programs to demonstrate its analysis capabilities and on generated programs to characterize its performance (\autoref{sec:examples_and_evaluation}).
\end{itemize}

\section{Background}
\label{sec:background}

\subsection{Equality Saturation}
\label{sec:background_eqsat}

Equality saturation \cite{e_peg} iteratively rewrites terms represented by an e-graph \cite{nelson1980} into new terms added into the e-graph---represented terms are never discarded.

\subsubsection{E-Graphs} We begin by describing the e-graph structure and some of its properties.

\begin{definition}[Term]
    A term is is a tree of function applications, where the leaves are $0$-ary function symbols and internal nodes with $k$ inputs are $k$-ary function symbols. The $i$th input of a node $n$ is written $n_i$. A term, its root node $n$, and the function symbol $f$ of $n$ are often conflated.
\end{definition}

\begin{definition}[E-Graphs]
    An e-graph is a pair of a \emph{hash-cons} and a \emph{union-find}, where:
    \begin{itemize}
        \item An \emph{e-node} $n$ is a pair of a $k$-ary function symbol and $k$ input e-class IDs (written $n_i$).
        \item An \emph{e-class ID} is an opaque identifier for an equivalence class of e-nodes.
        \item The hash-cons is a map from \emph{e-nodes} to \emph{e-class IDs} which uniquely names e-nodes. We write $[n]$ for the e-class ID of $n$ in the hash-cons.
        \item The union-find defines an equivalence relation over e-class IDs and a $\texttt{find}$ operation that maps each e-class ID to some canonical e-class ID for each equivalence class.
    \end{itemize}
\end{definition}

The key property of an e-graph is \emph{representation}, which defines what terms are ``in'' the e-graph.

\begin{definition}[Representation]
    Given a term $t$ and an e-graph, an e-class ID $c$ \emph{represents} $t$ when:
    \begin{itemize}
        \item There is an e-node $n$ where $\texttt{find}([n]) = \texttt{find}(c)$ and $t$ and $n$ share a $k$-ary function symbol.
        \item $n_i$ represents $t_i$ for all integers $i$ from $1$ to $k$.
    \end{itemize}
\end{definition}

The \emph{represented terms} of an e-class is the set of terms the e-class represents, which may be infinite.

\subsubsection{Equality Saturation}

Equality saturation consists of repeated iterations of rewriting, which can be implemented using two mutating operations on e-graphs, \emph{add} and \emph{merge}.

\begin{itemize}
    \item An e-node $n$ can be added to an e-graph. If $n$ was already in the hash-cons, then its existing e-class ID under $[\cdot]$ is returned. Otherwise, a fresh e-class ID is created, a mapping from $n$ to this ID is added to the hash-cons, and the ID is returned.
    \item Two e-class IDs $c_1$ and $c_2$ can be merged in the union-find.
\end{itemize}

Rewriting consists of two stages. The first queries the e-graph using the e-matching procedure to find represented terms of e-classes that match the left hand sides of rewrite rules. The second instantiates the right hand sides of rewrite rules to add terms into the e-graph and then unions the e-classes of the roots of those terms with the e-classes representing the matched terms from e-matching. Rewriting can never shrink the set of represented terms in an e-class.

\emph{Rebuilding} is a procedure which discovers equivalences implied by congruence. For example, if we have e-class IDs $c_1$ and $c_2$ and e-nodes $f(c_1)$ and $f(c_2)$ and we merge $c_1$ and $c_2$, we should also merge the e-class IDs of $f(c_1)$ and $f(c_2)$ (via congruence). In its most basic form, rebuilding can be implemented by scanning the hash-cons for e-nodes with non-canonical e-class ID inputs (according to $\texttt{find}$), adding new e-nodes with canonicalized inputs into the hash-cons, and merging the e-class IDs of the non-canonical and canonicalized e-nodes.

\subsubsection{E-Class Analysis}

An e-graph may also store an \emph{e-class analysis}, which associates each e-class ID with an element from some domain $\ecdomain$ with a meet operation. This requires a third operation on e-graphs, which associates some e-class ID with a value from $\ecdomain$. Rebuilding is extended to combine analysis results among e-class IDs that are in the same equivalence class using the meet operation.

\subsubsection{Versioned E-Graphs}

Versioned e-graphs can efficiently store multiple equivalence relations, identified with ``versions'', over the same set of e-nodes \cite{versioned_e_graphs}. A key feature of versioned e-graphs is that while the union find (and e-class analysis facts) are indexed by a version, the hash-cons gives an unambiguous, global naming of e-nodes to e-class IDs. Versions are structured in a hierarchy, where a child version automatically inherits all equivalences from its parent. 

\subsection{Abstract Interpretation and Symbolic Domains}

Abstract interpretation is a framework for approximating program behavior \cite{abstract_interpretation, systematic_program_analysis}. The concrete semantics of a program may be incomputable while an abstract semantics may be computable. If the abstract semantics over-approximates the concrete semantics, we can rule out certain program behaviors with the abstract semantics. 
Several domains use \emph{symbolic} information \cite{ssa_translation_ai, compiling_with_ai, alien_expressions, uf_domain, symbolic_methods_enhance_numerical_abstract_domains}, the most relevant of which for this work are the \emph{symbolic expression domain} \cite{ssa_translation_ai} and the \emph{congruence closure domain} \cite{alien_expressions}. The symbolic expression domain captures the essence of translating a program into \emph{static single assignment} (SSA) form by determining a symbolic expression for each program variable at each program point. At join points, symbolic variables are created that correspond to $\phi$ functions in normal SSA form. These symbolic variables are deterministically named and opaque (they are 0-ary function symbols), which allows the analysis to terminate. The congruence closure domain represents expressions in a program with \emph{symbolic values}, where symbolic values are constrained by a set of equalities. These equalities are stored in a shared e-graph.

\section{\upperdomainname{}}
\label{sec:constrained_symbolic_values}

\begin{figure}[htbp]
    \centering
    \begin{minipage}[c]{0.495\textwidth}
    \centering
    \begin{subfigure}[c]{0.65\textwidth}
    \centering
    \begin{lstlisting}[language=Rust,escapechar=|]
let x = 1, y = 2;|\label{code:running_example_y_assign}|
while x < 10 {
    x = x + 1;
    // Always false
    if y * x != x + x {
        y = 3;|\label{code:running_example_unreachable}|
    }
}\end{lstlisting}
    \caption{A simple imperative program.}
    \label{fig:running_example_imp}
    \end{subfigure}
    \begin{subfigure}[c]{\textwidth}
    \centering
    \begin{tikzpicture}[scale=1.2]
        \graph[no placement] {
            x0[as=${\svar{x}{0}}^{\textcolor{sval}{0}}$,at={(3,0)}];
            y0[as=${\svar{y}{0}}^{\textcolor{sval}{1}}$,at={(3.5,-0.3)}];
            y3[as=${\svar{y}{3}}^{\textcolor{sval}{5}}$,at={(0,0)}];
            x3[as=${\svar{x}{3}}^{\textcolor{sval}{4}}$,at={(1,0)}];
            ten[as=$10^{\textcolor{sval}{6}}$,at={(2,0)}];
            two[as=$2^{\textcolor{sval}{3}}$,at={(-0.35,-1)}];
            one[as=$1^{\textcolor{sval}{2}}$,at={(0.5,-0.5)}];
            lt[as=$<^{\textcolor{sval}{7}}$,at={(2.5,-1)}];
            true[as=$\text{True}^{\textcolor{sval}{8}}$,at={(3.5,-1)}];
            false[as=$\text{False}^{\textcolor{sval}{13}}$,at={(2.5,-2)}];
            p1[as=$+^{\textcolor{sval}{9}}$,at={(0.75,-1.2)}];
            t[as=$*^{\textcolor{sval}{10}}$,at={(0.2,-2)}];
            p2[as=$+^{\textcolor{sval}{11}}$,at={(1.3,-2)}];
            ne[as=$\ne^{\textcolor{sval}{12}}$,at={(0.9,-2.7)}];
            y9[as=${\svar{y}{9}}^{\textcolor{sval}{15}}$,at={(-1.0,0)}];
            x9[as=${\svar{x}{9}}^{\textcolor{sval}{14}}$,at={(1.7,-1)}];
            
            x3->p1;
            x3->lt;
            ten->lt;
            one->p1;
            two->t;
            p1->t;
            p1->[bend left=20]p2;
            p1->[bend right=20]p2;
            t->ne;
            p2->ne;
            y3--["\textcolor{black}{\scriptsize $\loc{3}$}",sval,dashed,thick]two;
            t--["\textcolor{black}{\scriptsize $\loc{8}$}",sval,dashed,thick]p2;
            ne--["\textcolor{black}{\scriptsize $\loc{8}$}" below,sval,dashed,thick]false;
            lt--["\textcolor{black}{\scriptsize $\loc{10}$}",sval,dashed,thick]false;
            lt--["\textcolor{black}{\scriptsize $\loc{4}$}",sval,dashed,thick]true;
            x9--["\textcolor{black}{\scriptsize $\loc{9}$}",sval,dashed,thick]p1;
            y9--["\textcolor{black}{\scriptsize $\loc{9}$}",sval,dashed,thick]y3;
            y9--["\textcolor{black}{\scriptsize $\loc{9}$}",sval,dashed,thick]two;
        };
    \end{tikzpicture}
    \caption{Versioned e-graph built by our analysis. \textcolor{sval}{Blue} super-scripts match each e-node to a symbolic value and dashed edges are equalities labeled by the most dominating location they were found in.}
    \label{fig:running_example_egraph}
    \end{subfigure}
    \end{minipage}
    \hfill
    \begin{minipage}[c]{0.48\textwidth}
    \centering
    \begin{subfigure}[c]{\textwidth}
    \centering
    \begin{tikzpicture}
        \graph[no placement, nodes={draw,thick}] {
            l0[as=$\entry$,at={(0,0)},label={[yshift=-6pt]right:\loc{0}}];
            l1[as={$x := 1$},at={(0,-0.75)},label={[yshift=-6pt]right:\loc{1}}];
            l2[as={$y := 2$},at={(0,-1.5)},label={[yshift=-6pt]right:\loc{2}}];
            l3[as=$\join$,at={(0,-2.25)},label={[yshift=-6pt]right:\loc{3}}];
            l4[as={$\guard\ x < 10$},at={(-0.5,-3)},label={[yshift=-6pt]right:\loc{4}}];
            l5[as={$x := x+1$},at={(-0.5,-3.75)},label={[yshift=-6pt]right:\loc{5}}];
            l6[as={$\guard\ y*x\ne x+x$},at={(2.7,-3.75)},label={[yshift=-6pt]right:\loc{6}}];
            l7[as={$y:=3$},at={(3.3,-4.5)},label={[yshift=-6pt]right:\loc{7}}];
            l8[as={$\guard\ \text{not}\ y*x\ne x+x$},at={(0,-4.5)},label={[yshift=-6pt]right:\loc{8}}];
            l9[as=$\join$,at={(0,-5.25)},label={[yshift=-6pt]right:\loc{9}}];
            l10[as={$\guard\ \text{not}\ x < 10$},at={(2.7,-2.25)},label={[yshift=-6pt]right:\loc{10}}];

            l0->[thick]l1;
            l1->[thick]l2;
            l2->[thick]l3;
            l4->[thick]l5;
        };
        \draw[<-,thick] (l4.north -| l3) -- (l3);
        \draw[->,thick] (l6.south -| l7) -- (l7);
        \draw[->,thick,rounded corners] (l7.south) |- (l9.east);
        \draw[->,thick] (l5.east) -- (l6.west);
        \draw[<-,thick] (l8.north -| l5) -- (l5);
        \draw[->,thick] (l8.south -| l9) -- (l9);
        \path (l8.west) ++(-0.2,0) coordinate (back);
        \draw[->,thick,rounded corners] (l9.west) -- (l9.west -| back) |- (l3.west);
        \draw[->,thick] (l3.east) -- (l10.west);
    \end{tikzpicture}
    \caption{The same program as \autoref{fig:running_example_imp}, shown as a control flow graph (using more readable syntax).}
    \label{fig:running_example_cfg}
    \end{subfigure}
    \end{minipage}
    \begin{subfigure}[c]{\textwidth}
    \centering
    \[
    \renewcommand{\wedge}{\quad}
    \begin{array}{@{}l@{\quad}l@{\quad}l@{}}
        l & \sigma^\#(l) & \phi(l),
         \text{ as a conjunction separated by space for clarity}
         \\
        \midrule
        \loc{0} & [x\mapsto \sval{0}, y\mapsto \sval{1}]
            & \sval{0}=\svar{x}{0}\wedge\sval{1}=\svar{y}{0} \\
        \loc{1} & \sigma^\#(\loc{0})[x\mapsto \sval{2}]
            & \phi(\loc{0})\wedge\sval{2}=1\wedge\derived{\sval{2}\in[1,1]} \\
        \loc{2} & \sigma^\#(\loc{1})[y\mapsto \sval{3}]
            & \phi(\loc{1})\wedge\sval{3}=2\wedge\derived{\sval{3}\in[2,2]} \\
        \loc{3} & [x\mapsto \sval{4},y\mapsto \sval{5}]
            & \phi(\loc{2})\wedge\sval{4}=\svar{x}{3}\wedge\sval{5}=\svar{y}{3}\wedge\sval{3}=\sval{5}\wedge\sval{5}\in[2,2]\wedge\derived{\sval{4}\in[1,10]} \\
        \loc{4} & \sigma^\#(\loc{3})
            & \phi(\loc{3})\wedge\sval{6}=10\wedge\sval{7}=(\sval{4}<\sval{6})\wedge\sval{8}=\text{True}\wedge\sval{7}=\sval{8} \\
            & & \phantom{\phi(\loc{3})}\wedge\derived{\sval{4}\in[1,9]}\wedge\derived{\sval{6}\in[10,10]} \\
        \loc{5} & \sigma^\#(\loc{4})[x\mapsto \sval{9}]
            & \phi(\loc{4})\wedge\sval{9}=\sval{4}+\sval{2}\wedge\derived{\sval{9}\in[2,10]} \\
        \loc{6}, \loc{7} & \multicolumn{2}{@{}l@{}}{\derived{s^\#(\loc{6})}=s^\#(\loc{7})=\bot} \\
        \loc{8} & \sigma^\#(\loc{5})
            & \phi(\loc{5})\wedge\sval{10}=\sval{5}*\sval{9}\wedge\sval{11}=\sval{9}+\sval{9}\wedge\sval{12}=(\sval{10}\ne\sval{11})\wedge\sval{13}=\text{False} \\
            & & \phantom{\phi(\loc{5})}\wedge\sval{12}=\sval{13}\wedge\derived{\sval{10}=\sval{11}}\wedge\derived{\sval{10}\in[4,20]}\wedge\derived{\sval{11}\in[4,20]} \\
        \loc{9} & [x\mapsto \sval{14},y\mapsto \sval{15}]
            & \phi(\loc{8})\wedge\sval{14}=\svar{x}{9}\wedge\sval{15}=\svar{y}{9}\wedge\sval{9}=\sval{14}\wedge\sval{5}=\sval{15} \\
            & & \phantom{\phi(\loc{8})}\wedge\sval{14}\in[2,10]\wedge\sval{15}\in[2,2]\wedge\derived{\sval{3}=\sval{15}} \\
        \loc{10} & \sigma^\#(\loc{3})
            & \phi(\loc{3})\wedge\sval{6}=10\wedge\sval{7}=(\sval{4}<\sval{6})\wedge\sval{13}=\text{False}\wedge\sval{7}=\sval{13} \\
            & & \phantom{\phi(\loc{3})}\wedge\derived{\sval{4}\in[10,10]}\wedge\derived{\sval{6}\in[10,10]}\wedge\derived{\sval{4}=\sval{6}}
    \end{array}
    \]
    \caption{$s^\#$ is the flow-sensitive analysis and $(\sigma^\#(l), \phi(l))\triangleq s^\#(l)$ (when $s^\#(l)\ne\bot$), using rewrites $2*v\rightarrow v+v$ and $v\ne v\rightarrow \text{False}$, and interval e-class analysis. The shaded constraints, and $s^\#(\loc{6})$, are direct results from the local decreasing iteration of equality saturation.}
    \label{fig:running_example_domain}
    \end{subfigure}
    \caption{Equality saturation as an analysis on a running example. \textcolor{sval}{Blue} subscripts indicate symbolic values and \textcolor{location}{red} subscripts indicate locations.}
    \label{fig:running_example}
\end{figure}

\begin{figure}[t]
    \centering
    \begin{gather*}
        l\in\locs\ \text{(locations)}\quad c\in\cvals\ \text{(concrete values)}\quad x\in\pvars\ \text{(program variables)}\quad g(l)\in\states\ \text{(states)}\\
        e\in\pexprs\ \text{(expressions)}\quad \sigma\in\Sigma\ \text{(stores)}\quad \transfer\in\mathcal{P}(\concretedomain)\rightarrow\mathcal{P}(\concretedomain)\ \text{(concrete transfer function)}
    \end{gather*}
    \rule{\linewidth}{1pt}
    \begin{gather*}
        v\in\svals\ \text{(symbolic values)}\quad \phi\in\scons\ \text{(constraints)}\quad \model\in\models\ \text{(structures)}\quad (\sigma^\#,\phi)\in\Sigma^\#\ \text{(CSV domain)}\\
        x_l\in\svars\ \text{(symbolic variables)}\quad s^\#\in(\flowdomain)\ \text{(flow-sensitive CSV domain)}\\
        \alpha\in\ecdomain\ \text{(e-class analysis domain)}\quad \eqsat\in\scons\rightarrow\scons_{\bot}\ \text{(equality saturation)}\\
        \gamma_{\Sigma^\#}\in\Sigma^\#\rightarrow\mathcal{P}(\Sigma)\ \text{(concretize CSV)}\quad\gamma\in\flowdomain\rightarrow\mathcal{P}(\concretedomain)\ \text{(concretize flow-sensitive CSV)}\\
        \abstransfer,\abstransfer_{\eqsat}\in(\flowdomain)\rightarrow(\flowdomain)\ \text{(abstract transfer functions)}\\
    \end{gather*}
    \caption{Glossary of imperative language (top) and CSV domain (bottom).}
    \label{fig:glossary}
\end{figure}

We define the CSV domain over a simple imperative language. Programs are control flow graphs with assignments to variables, guards that gate control, and join points. Unlike the symbolic expression domain, our domain incorporates guard conditions. We describe how equality saturation constitutes a local decreasing iteration on this domain. We also describe how e-class analysis constitutes combining other abstract domains with our domain. E-class analysis incorporates domains \emph{over symbolic values}, rather than program variables. Lesbre and Lemerre show that numerically analyzing symbolic values during a symbolic analysis is more precise than a reduced product between the symbolic and numerical analyses \cite{compiling_with_ai}. This result translates to e-class analysis.

We show an example program and its analysis in \autoref{fig:running_example}. To realize that $y$ is always $2$ (after \autoref{code:running_example_y_assign}), we must perform rewriting to discover that $2*x=x+x$, so the statement at \autoref{code:running_example_unreachable} is unreachable. However, this reasoning depends on assuming that $y$ is always $2$. This is a classic example of \emph{optimistic} analysis \cite{combining_analyses}. The rewriting that discovers $2*x=x+x$ must be done simultaneously as unreachable code analysis. The analysis result for this program is shown in \autoref{fig:running_example_domain}, and consists of an \emph{abstract store} ($s^\#$) per location. Each abstract store consists of a variable map ($\sigma^\#$) and a constraint ($\phi$). At every location except $\loc{0}$ and $\loc{1}$, $\sigma^\#$ maps $y$ to $\sval{3}$ and $\phi$ contains the constraint $\sval{3} = 2$, which encodes our goal. Equality saturation is used to determine this---our analysis can prove that $\loc{7}$ is unreachable by using rewriting to find a contradiction at $\loc{7}$. Our analysis can also determine that $x$ is $10$ after exiting the loop, through the use of the interval domain in e-class analysis (notice that $\sigma^\#(\loc{10})(x) = \sval{4}$ and $\phi(\loc{10})$ contains $\sval{4}=10$). This analysis requires recording flow-sensitive analysis information (inside the loop $x$ is less than $10$, shown by $\phi(\loc{4})$ containing $\sval{4} \in [1,9]$, and after the loop $x$ is at least $10$, shown by $\phi(\loc{10})$ containing $\sval{4} \in [10,10]$.).

\subsection{A Simple Imperative Language}
\label{sec:language}

A program consists of a flow graph between states ($\states$), identified by locations ($\locs$). These states refer to program expressions ($\pexprs$) over program variables ($\pvars$).
\begin{definition}[Imperative Programs]
    A program consists of a finite set $\locs$ of locations and a function $g \in \locs \rightarrow \states$ from location to state, where:
    \begin{itemize}
        \item $\cvals$ is the set of concrete values.
        \item $\pvars$ is the set of program variables.
        \item $e \in \pexprs \triangleq x\ |\ f(e^k)$ for all $x \in \pvars$ and $k$-ary function symbols $f$.
        \item $\states \triangleq \entry\ |\ \assign(l, x, e)\ |\ \guard(l, c, e)\ |\ \join(l, l')$ for all $x \in \pvars, e \in \pexprs, c\in\cvals, l,l' \in \locs$. The set of states in a program is the image of $g$ (only these states matter in \autoref{def:concrete_semantics}).
        \item There is a distinguished $\loc{0} \in \locs$ where $\forall l \in \locs, l = \loc{0} \iff g(l) = \entry$.
        \item $g$ forms a \emph{flow-graph}---there is a path from $\loc{0}$ to every location.
    \end{itemize}
\end{definition}

In our examples (such as \autoref{fig:running_example_cfg}), we replace $\assign$ and $\guard$ states with more readable syntax and we elide location arguments, since these are inferrable from the edges of the graph.

\begin{definition}[Concrete Semantics]
\label{def:concrete_semantics}
    The transition semantics of a program are given by:
    \begin{itemize}
        \item $\Sigma \triangleq \pvars \rightarrow \cvals$ is the set of stores---a store maps each program variable to a concrete value.
        \item $\denote{\cdot} \in \pexprs \rightarrow \Sigma \rightarrow \cvals$ evaluates an expression, given a store, to a value, where $\denote{x}(\sigma) = \sigma(x)$ and $\denote{f(e_1,\ldots,e_k)}(\sigma)=f(\denote{e_1}(\sigma),\ldots,\denote{e_k}(\sigma))$ (assuming $f \in \cvals^k \rightarrow \cvals$).
        \item $\rightarrowtail\ \in (\concretedomain) \times (\concretedomain)$ is the transition relation between pairs of locations and stores, where: \begin{itemize}
            \item If $g(l) = \assign(l', x, e)$, then $\forall \sigma \in \Sigma, (l', \sigma) \rightarrowtail (l, \sigma[x\mapsto\denote{e}(\sigma)])$
            \item If $g(l) = \guard(l', c, e)$, then $\forall\sigma\in\Sigma, \denote{e}(\sigma) = c \implies (l', \sigma) \rightarrowtail (l, \sigma)$
            \item If $g(l) = \join(l', l'')$, then $\forall\sigma\in\Sigma, (l', \sigma) \rightarrowtail (l, \sigma) \wedge (l'', \sigma) \rightarrowtail (l, \sigma)$
        \end{itemize}
        \item The set of reachable states is the least fixpoint of $\transfer(S) \triangleq (\{\loc{0}\} \times \Sigma)\ \cup\ \{s' | \exists s \in S, s \rightarrowtail s'\}$. Note that this is the same as the transitive closure of $\rightarrowtail$ starting from all states at $l_0$.
    \end{itemize}
\end{definition}

\begin{example}
    In \autoref{fig:running_example_cfg}, $(\loc{3}, [x\mapsto1,y\mapsto2])$ and $(\loc{10}, [x\mapsto10, y\mapsto2])$ are reachable states, while no reachable state has location $\loc{6}$ nor contains the mapping $y\mapsto3$.
\end{example}

\subsection{Equality Constraints over Symbolic Values}

Our abstract domain records (sometimes relational) information about program variables with constraints on \emph{symbolic values}. Symbolic values, written $\svals$, have no particular internal structure except for that they can always be freshly minted. We use constraints over $\svals$, written $\scons$, to constrain the concrete values that symbolic values can simultaneously evaluate to.

\begin{definition}[Symbolic Values and Their Equality Constraints] We define:
\label{def:symbolic_constraints}
\begin{itemize}
    \item $\svals$ is the set of symbolic values.
    \item $\phi\in\scons\triangleq \top\ |\ v=v'\ |\ v = f(v^k)\ |\ \phi_1\wedge\phi_2$ for all $v,v' \in \svals$, $v^k \in \svals^k$, and $k$-ary function symbols $f$.
    \item A \emph{structure} $\model \in \models \triangleq \svals \rightarrow \cvals$ is \emph{a model of} $\phi \in \scons$ (written $\model\entails\phi$) if it satisfies all of the equalities in $\phi$, given interpretations for all function symbols.
\end{itemize}
\end{definition}

\begin{example}
    $\sval{0} = \sval{1} \wedge \sval{1} = 1$ has the model $[\sval{0} \mapsto 1,\sval{1}\mapsto 1]$ ($1$ is a $0$-ary function symbol whose interpretation is $1 \in \cvals$). For $\cvals \triangleq \mathbb{Z}$ and the usual $+$, $\sval{0} = \sval{1}\wedge\sval{0} = \sval{1} + \sval{2}\wedge\sval{2}=1$ has no model. A constraint like $h(\sval{0}) = f(g(\sval{1}))$ can be represented as $\sval{2}=h(\sval{0})\wedge\sval{3}=g(\sval{1})\wedge\sval{4}=f(\sval{3})\wedge\sval{2}=\sval{4}$.
\end{example}

For $\phi_1,\phi_2\in\scons$, we say that $\phi_1\entails\phi_2$ when all models of $\phi_1$ are also models of $\phi_2$ and we say $\phi_1\derives\phi_2$ when all constraints in $\phi_2$ are also constraints in $\phi_1$. Reflexivity is always derivable ($\forall\phi\in\scons,v\in\svals, \phi\derives v=v$). When adding constraints of the form $v=f(v^k)$, we assume that the name of the symbolic value $v$ is uniquely determined by the function symbol and the input symbolic values.
In practice, this is implemented using hash-consing.
This is a necessary assumption for our analysis to terminate. When we mint a symbolic value based on a function symbol and its input symbolic values, we call that symbolic value ``determined''.

In \autoref{sec:domain}, we need to convert program expressions into sets of symbolic constraints.

\begin{definition}[Substitution] We define a function $\subst \in \pexprs \rightarrow (\pvars \rightarrow \svals) \rightarrow \svals \times \scons$, where:
\label{def:subst}
    \begin{itemize}
        \item For $x \in \pvars$, $\subst(x)(\sigma^\#) \triangleq (\sigma^\#(x), \top)$.
        \item For $f(e_1,\ldots,e_k) \in \pexprs$, let $v_i, \phi_i = \subst(e_i)(\sigma^\#)$ and $\phi=\bigwedge_i\phi_i$, then $\subst(f(e_1,\ldots,e_k))(\sigma^\#)\triangleq(v, \phi \wedge v=f(v_1,\ldots,v_k))$ where $v$ is a determined symbolic value.
    \end{itemize}
\end{definition}

We also refer to the \emph{join} of two conjunctions of constraints. For $\phi_1,\phi_2,\phi_3\in\scons$, $\phi_3$ is \emph{a join of} $\phi_1$ and $\phi_2$ (written $\phi_1 \sqcup \phi_2 \entails \phi_3$) when $\phi_1 \entails \phi_3$ and $\phi_2 \entails \phi_3$. We refer to over-approximations of the join, rather than the join itself, since the join of two formulas of equalities of uninterpreted functions cannot always be finitely represented \cite{cong_closure_join}. In particular, we use the $\sqcup'$ operator to compute the most precise constraint that is derivable from both joined constraints (that is, $\phi_1\derives\phi_1\sqcup'\phi_2$ and $\phi_2\derives\phi_1\sqcup'\phi_2$). The result of $\sqcup'$ is always finite, since it is effectively the intersection of two conjunctions of constraints. Note that a \emph{subset} of a conjunction of constraints is an \emph{over-approximation} of the conjunction, because it admits a superset of models.

\subsection{The \upperdomainname{} Domain}
\label{sec:domain}

We define the CSV domain (written $\Sigma^\#$), which abstracts a concrete store, by 1) mapping each concrete variable to a symbolic value and 2) constraining the models of the symbolic values via equality constraints. Different program variables are related by the constraints that restrict the models of the symbolic values. The \emph{flow-sensitive} CSV domain is $s^\#\in\flowdomain$, where $\Sigma^\#_\bot \triangleq \Sigma^\# \cup \{\bot\}$---if a location maps to $\bot$, then the location is unreachable. Note that we will often instead write $\sigma^\#(l)$ and $\phi(l)$ where $(\sigma^\#(l), \phi(l)) \triangleq s^\#(l)$ (when $s^\#(l) \ne \bot$).

\begin{definition}[The CSV Domain]
    Our primary domain consists of:
    \begin{itemize}
        \item $\Sigma^\# \triangleq (\pvars \rightarrow \svals) \times \scons$, and for $(\sigma^\#,\phi)\in\Sigma^\#$, we assume that every symbolic value in the image of $\sigma^\#$ is determined in $\phi$. $\sigma^\#$ is called the \emph{variable mapping} and $\phi$ is called the \emph{constraint}.
        \item $\Sigma^\#$ and $\Sigma$ are related by $\gamma_{\Sigma^\#} \in \Sigma^\#\rightarrow\mathcal{P}(\Sigma)$, where $\gamma_{\Sigma^\#}(\sigma^\#, \phi)\triangleq\{\model\circ\sigma^\#\ |\ \model\in\models,\model\entails\phi\}$, which constructs concrete stores by composing the variable mapping and the models of the constraint.
        \item $s^\#\in\flowdomain$ is the flow-sensitive CSV domain.
        \item $\flowdomain$ and $\mathcal{P}(\concretedomain)$ are related by $\gamma \in (\flowdomain) \rightarrow \mathcal{P}(\concretedomain)$, where: \begin{gather*}
            \gamma(s^\#) \triangleq \bigcup_{l \in \locs}\{(l, \sigma)\ |\ s^\#(l)\ne\bot\wedge\sigma\in\gamma_{\Sigma^\#_\bot}(s^\#(l))\}
        \end{gather*}
    \end{itemize}
\end{definition}

$\gamma_{\Sigma^\#}$ uses the models of the constraints in an abstract store to generate concrete stores. Specifically, since $\sigma^\#$ is a map from program variables to symbolic values and a model is a map from symbolic values to concrete values, $\gamma_{\Sigma^\#}$ simply composes the two to get a concrete store, which is a map from program variables to concrete values. $\gamma_{\Sigma^\#}$ generates such a concrete store from each model of the constraints. $\gamma$ transforms the flow-sensitive abstraction into a set of reachable states by using $\gamma_{\Sigma^\#}$ at individual locations, except that there are no states at a location when $s^\#(l) = \bot$.

\begin{example}
    In \autoref{fig:running_example_domain}, all models of $\phi(\loc{10})$ map $\sval{5}$ to $2$ and $\sigma^\#(\loc{10})$ maps $y$ to $\sval{5}$, so all states in $\gamma(s^\#)$ at $\loc{10}$ map $y$ to $2$. $s^\#(\loc{6}) = s^\#(\loc{7}) = \bot$, so $\gamma(s^\#)$ contains no states at $\loc{6}$ or $\loc{7}$.
\end{example}

These constraints allow us to encode similar information as symbolic expression analysis \cite{ssa_translation_ai}. If we want to encode that a symbolic value is an expression, we add a constraint equating the symbolic value with the root function of the expression applied to symbolic values representing sub-expressions. This intuition is captured precisely in \autoref{def:subst}. However, our domain can also represent that two symbolic values are equal, even when they correspond to different expressions.

The analysis operations consist of abstractions of the $\entry$, $\assign$, $\guard$, and $\join$ states ($\absentry$, $\absassign$, $\absguard$, and $\absjoin$) and a function $\mathcal{F}^\#$ that iterates the flow-sensitive abstraction.

\begin{definition}[$\absentry$, $\absassign$, $\absguard$, and $\absjoin$]
\label{def:abstract_transformers}
    $\absentry \in \Sigma^\#$, $\absassign \in \Sigma^\#_\bot \times \pvars \times \pexprs \rightarrow \Sigma^\#_\bot$, $\absguard \in \Sigma^\#_\bot \times \cvals \times \pexprs \rightarrow \Sigma^\#_\bot$, and $\absjoin \in \locs\times\Sigma^\#_\bot \times \Sigma^\#_\bot \rightarrow \Sigma^\#_\bot$ where:
    \begin{gather*}
        \absentry\triangleq([x\in\pvars\mapsto v_x], \bigwedge_{x\in\pvars}v_x=\svar{x}{0})\quad\text{where $v_x$ is determined}\\
        \absassign(s^\#, x, e) \triangleq \begin{cases}
            \text{let}\ v,\phi'=\subst(e)(\sigma^\#)\ \text{in}\ (\sigma^\#[x\mapsto v], \phi \wedge \phi') & s^\#=(\sigma^\#, \phi)\\
            \bot & s^\# = \bot
        \end{cases}\\
        \absguard(s^\#, c, e) \triangleq \begin{cases}
            \text{let}\ v,\phi'=\subst(e)(\sigma^\#)\ \text{in}\ (\sigma^\#, \phi \wedge \phi' \wedge v_c = c \wedge v = v_c) & s^\#=(\sigma^\#, \phi)\\
            \bot & s^\# = \bot
        \end{cases}\\\text{where $v_c$ is determined}\\
        \absjoin(l, s^\#_1, s^\#_2) \triangleq \begin{cases}
            (\sigma, (\phi_1 \sqcup' \phi_2) \wedge \bigwedge_{x\in\pvars} v_x=x_l \wedge \psi) & s^\#_1=(\sigma^\#_1, \phi_1) \wedge s^\#_2=(\sigma^\#_2, \phi_2) \\
            (\sigma, \phi_1 \wedge \bigwedge_{x\in\pvars} v_x=x_l \wedge \psi) & s^\#_1=(\sigma^\#_1, \phi_1) \wedge s^\#_2=\bot \\
            (\sigma, \phi_2 \wedge \bigwedge_{x\in\pvars} v_x=x_l \wedge \psi) & s^\#_1=\bot \wedge s^\#_2=(\sigma^\#_2, \phi_2) \\
            \bot & s^\#_1=\bot\wedge s^\#_2=\bot
        \end{cases}\\\text{where $v_x$ is determined, $\sigma\triangleq[x\in\pvars\mapsto v_x]$, and}\\
        \psi\triangleq\bigwedge\{v_x=v'\ |\ x\in\pvars,v'\in\svals,(s^\#_1=\bot\vee\phi_1\derives\sigma^\#_1(x)=v')\wedge(s^\#_2=\bot\vee\phi_2\derives\sigma^\#_2(x)=v')\}\ \wedge\\
        \bigwedge\{v_x=v_y\ |\ x,y\in\pvars, (s^\#_1=\bot \vee \phi_1\derives\sigma^\#_1(x)=\sigma^\#_1(y))\wedge(s^\#_2=\bot \vee \phi_2\derives\sigma^\#_2(x)=\sigma^\#_2(y))\}
    \end{gather*}
\end{definition}

$\absassign$ assigns to a program variable an expression substituted with the preceding abstract store. The created symbolic value is constrained by $\subst$. $\absguard$ evaluates the condition and adds the constraint that the created symbolic value is equal to the expected value, because in all reachable states at the guard's location the condition must evaluate to the expected value. It is possible for the constraint after a guard to have no model due to that location being unreachable.

$\absentry$ and $\absjoin$ are trickier to define. On entry, what function symbol can variables map to (in our concrete semantics, variables may start with any value)? At a join point, when a variable maps to two different symbolic values in the preceding abstract stores, what symbolic value should it map to in the joined abstract store? We solve both problems using a technique from symbolic expression analysis, which is to deterministically create \emph{symbolic variables} (written $\svars$) that represent the values of program variables at join points \cite{ssa_translation_ai}. Symbolic variables are interpreted as producing any value from $\cvals$, but they are otherwise ordinary $0$-ary function symbols.

We name symbolic variables with program variables and locations ($\svars\triangleq\pvars\times\locs$, and we write $x_l$ instead of $(x, l)$). $\absentry$ maps each program variable to a symbolic variable at $\loc{0}$---each created symbolic variable is different, and symbolic variables can evaluate to any value from $\cvals$, so this captures that program variables may start with any assignment on program entry. $\absjoin$ maps each program variable to a symbolic value determined by a symbolic variable. The auxiliary $\psi$ equates the symbolic value for a variable $x$ with 1) any symbolic value that $x$ is equal to in both preceding abstract stores and 2) any symbolic value for another variable $y$ if $x$ and $y$ map to equal symbolic values in both preceding abstract stores. $\absjoin$ must take in a location to name the created symbolic variables, allowing the analysis to terminate \cite{ssa_translation_ai}. A difference in our domain is that we unconditionally create a symbolic variable per program variable, as long as the join state is reachable. This simplifies the definition of $\absjoin$, enables some of our proofs (see \autoref{sec:dominance_proof}), and does not harm precision (adding constraints cannot grow the set of models).

The main transfer function is $\abstransfer$, which iterates the flow-sensitive abstraction by simultaneously applying the appropriate transfer function at each location to compute new abstract stores.

\begin{definition}[Flow-Sensitive Transfer Function] The transfer function for $\flowdomain$ is:
    \begin{gather*}
        \abstransfer(s^\#)(l)\triangleq \begin{cases}
            \absentry & g(l) = \entry\\
            \absassign(s^\#(l'), x, e) & g(l) = \assign(l', x, e)\\
            \absguard(s^\#(l'), c, e) & g(l) = \guard(l', c, e)\\
            \absjoin(l, s^\#(l'), s^\#(l'')) & g(l) = \join(l', l'')\\
        \end{cases}
    \end{gather*}
\end{definition}

\begin{example}
    In \autoref{fig:running_example_cfg} and \autoref{fig:running_example_domain}, we have:
    \begin{itemize}
        \item $g(\loc{0})=\entry$, so $\phi(\loc{0})$ is $\sval{0}=\svar{x}{0}\wedge\sval{1}=\svar{y}{0}$ and $\sigma^\#(\loc{0})$ is $[x\mapsto\sval{0},y\mapsto\sval{1}]$.
        \item $g(\loc{5})=\assign(\loc{4}, x, x+1)$, so $\phi(\loc{5})$ contains $\phi(\loc{4})$ and $\sval{9}=\sval{4}+\sval{2}$, and $\sigma^\#(\loc{5})$ maps $x$ to $\sval{9}$.
        \item $g(\loc{4})=\guard(\loc{3}, \text{True}, x<10)$, so $\phi(\loc{4})$ contains $\phi(\loc{3})$ as well as $\sval{6}=10$ and $\sval{7}=\sval{4}<\sval{6}$ from the call to $\text{subst}$ and $\sval{8}=\text{True}$ and $\sval{7}=\sval{8}$ to constrain the condition.
        \item $g(\loc{3})=\join(\loc{2}, \loc{9}))$, so $\phi(\loc{3})$ contains $\sval{4}=\svar{x}{3}$ and $\sval{5}=\svar{y}{3}$---since $\sigma^\#(\loc{2})(y)=\sval{3}$, $\sigma^\#(\loc{9})(y)=\sval{15}$, and $\phi(\loc{9})$ contains $\sval{3}=\sval{15}$, $\phi(\loc{3})$ also contains $\sval{3}=\sval{5}$.
    \end{itemize}
\end{example}

\subsection{Equality Saturation as a Local Decreasing Iteration}
\label{sec:local_decreasing_iteration}

The analysis described above is not particularly interesting (at least when compared with symbolic expression analysis) without a mechanism for local reasoning about symbolic values. For example, while guard conditions are technically incorporated into the analysis, they are not used to, for example, prove that certain locations are unreachable. We propose to incorporate a \emph{local decreasing iteration} to enhance the analysis \cite{granger_product}. In particular, we argue that the appropriate local decreasing iteration for our analysis corresponds to equality saturation.

\begin{example}
    Consider $\phi \triangleq \sval{1}=\sval{2}>\sval{2}\wedge\sval{1}=\text{True}$. After applying the rule $v > v \rightarrow \text{False}$, we see that $\sval{1}$ is constrained to be equal to $\text{True}$ and $\text{False}$ simultaneously, so there is no model for $\phi$. An abstract store containing $\phi$ can be refined to $\bot$.
\end{example}

\begin{example}
    Consider $\loc{6}$ in \autoref{fig:running_example_cfg}---when interpreting $g(\loc{6})$, we generate the constraint $\sval{10}=\sval{3}*\sval{9}\wedge\sval{11}=\sval{9}+\sval{9}\wedge\sval{12}=(\sval{10}\ne\sval{11})\wedge\sval{8}=\text{True}\wedge\sval{8}=\sval{12}$. By the rewrite $2*v\rightarrow v+v$, we can discover $\sval{10}=\sval{11}$, and by the rewrite $v\ne v\rightarrow\text{False}$, we can discover $\sval{13}=\text{False}$ and $\sval{12}=\sval{13}$. This constrains $\sval{12}$ to be both $\text{True}$ and $\text{False}$, so there is no model and we can refine $s^\#(\loc{6})$ to $\bot$.
\end{example}

We do not define a function that implements equality saturation (this definition depends on what rewrite rules are used). Instead, we describe what properties such a function should have.

\begin{definition}[Equality Saturation Iteration]
\label{def:eqsat_iter}
    A function $\eqsat \in \scons \rightarrow \scons_\bot$ is an \emph{equality saturation iteration} function if:
    \begin{enumerate}
        \item $\eqsat$ refines conjunctions of constraints, or $\forall \phi \in \scons, \eqsat(\phi) \derives \phi$ (where $\forall\phi\in\scons,\bot \derives \phi$).
        \item $\eqsat$ is monotonic, or $\forall \phi_1, \phi_2 \in \scons, \phi_1 \derives \phi_2 \implies \eqsat(\phi_1) \derives \eqsat(\phi_2)$ (where $\bot \derives \bot$).
        \item $\eqsat$ preserves models, or $\forall \phi \in \scons, \model\in\models, \model\entails\phi\iff\model\entails\eqsat(\phi)$ (where $\forall\model\in\models,\model\not\entails\bot$).
        \item $\eqsat$ does not create symbolic variables, or for all $\phi\in\scons$, if $\eqsat(\phi)$ contains an equation of the form $v=x_l$, then $\phi$ also contains this equation. Note that $\eqsat$ may create new symbolic \emph{values}.
    \end{enumerate}
\end{definition}

Note that $\eqsat$ operates on constraints directly and does not depend on program structure from $g$, locations from $\flowdomain$, or variable mappings from an abstract store. This is by design---equality saturation is adept at reasoning about terms (which in $\scons$ are represented by equalities between symbolic values) \cite{egg, e_peg}, but struggles to reason about unstructured control flow directly. The first three properties of $\eqsat$ are standard for local decreasing iterations \cite{granger_product} and for equality saturation \cite{egglog}---$\eqsat$ should make the abstraction more precise, should be monotonic, and should preserve the concretization (which is achieved by preserving the models of the constraints). The fourth property is needed for soundness, though the reason is a bit technical (see \autoref{sec:soundness_proof}). Intuitively, this property is acceptable because equality saturation should treat symbolic variables like opaque, uninterpreted values. Notably, no property of $\eqsat$ requires repeated applications to reach a fixpoint---in general, equality saturation does not saturate \cite{semantic_eqsat}. Thus, we must settle for an implementation of $\eqsat$ that is incomplete ($\eqsat$ can model a fixed number of iterations of equality saturation internally).

\begin{definition}[$\abstransfer_{\eqsat}$]
We can refine the analysis transfer function to apply $\eqsat$ at each step:
\begin{gather*}
    \abstransfer_{\eqsat}(s^\#)(l) \triangleq \begin{cases}
        \text{let}\ \sigma^\#,\phi=\abstransfer(s^\#)(l)\ \text{in}\ (\sigma^\#, \eqsat(\phi)) & s^\#(l) \ne \bot \wedge \eqsat(\phi)\ne\bot\\
        \bot & \text{otherwise}
    \end{cases}
\end{gather*}
\end{definition}

\subsection{Combination with Other Abstract Domains via E-Class Analysis}
\label{sec:e_class_analysis}

Abstract domains are often combined \cite{survey_product_operators, open_product, granger_product, systematic_program_analysis, combining_abstract_interpreters}, since results in one domain may be useful to refine results in another. Combining domains in a single abstract interpretation is more precise than running analyses separately \cite{combining_analyses}, so this capability is desirable. Indeed, since the flow-sensitive CSV domain is a standard flow-sensitive abstraction of each program variable, it can be combined with other domains that analyze each variable at each program point via a reduced product. However, we advocate instead to incorporate domains over \emph{symbolic values}---this corresponds to \emph{e-class analysis}, a previously proposed framework for analyzing e-graphs \cite{egg, egraphs_plus_ai}, and the logical product operator \cite{combining_abstract_interpreters}. Prior work shows that for non-relational numerical analyses, analyzing symbolic values (in the context of symbolic expression analysis) is more precise than an analysis over variables \cite{compiling_with_ai}.

To model e-class analysis, we introduce \emph{analysis constraints} over symbolic values.

\begin{definition}[E-Class Analysis] We add analysis constraints as:
\label{def:e_class_analysis}
\begin{itemize}
    \item $\ecdomain$ is the e-class analysis domain and is a complete lattice related to $\cvals$ by $\gamma_{\ecdomain} \in \ecdomain \rightarrow \mathcal{P}(\cvals)$ where $\forall\alpha_1,\alpha_2\in\ecdomain,\gamma_{\ecdomain}(\alpha_1)\cap\gamma_{\ecdomain}(\alpha_2)\subseteq\gamma_{\ecdomain}(\alpha_1\sqcap\alpha_2)\wedge\gamma_{\ecdomain}(\alpha_1)\cup\gamma_{\ecdomain}(\alpha_2)\subseteq\gamma_{\ecdomain}(\alpha_1\sqcup\alpha_2)$ (join and meet in the e-class analysis domain over-approximate union and intersection in the concrete domain).
    \item $\phi\in\scons\triangleq \top\ |\ v=v'\ |\ v = f(v^k)\ |\ v \in \alpha\ |\ \phi_1\wedge\phi_2$ for all $v,v' \in \svals$, $v^k \in \svals^k$, $k$-ary function symbols $f$, and $\alpha\in\ecdomain$.
    \item A structure $\model$ satisfies a constraint $v \in \alpha$ when $\model(v) \in \gamma_{\ecdomain}(\alpha)$.
    \item If $\phi\derives v\in\alpha_1$ and $\alpha_1 \sqsubseteq \alpha_2$, then $\phi\derives v\in\alpha_2$.
\end{itemize}
\end{definition}

E-class analysis constraints restrict the models of symbolic values to be within the concretizations of the values from $\ecdomain$. For example, in the interval domain, the constraint $\sval{0}\in[0,10]$ constrains the models of $\sval{0}$ to be at least $0$ and at most $10$. Weakening an analysis constraint is always sound (since $\gamma_{\ecdomain}$ is monotonic), just like forgetting a constraint is always sound.

\begin{example}
    Consider $\ecdomain$ to be the parity lattice and $\phi\triangleq\sval{1}=0\wedge\sval{2}=2\wedge\sval{3}=\sval{4}\%\sval{2}\wedge\sval{5}=(\sval{3}==\sval{1})\wedge\sval{5}=\text{True}\wedge\sval{6}=3\wedge\sval{7}=\sval{6}*\sval{4}$. Through backwards reasoning, we can use the fact that the test $\sval{4} \% 2 == 0$ is true to determine that $\sval{4}$ is even. Then, through forwards reasoning, we can determine that $3*\sval{4}$ is even. Thus, the refined $\phi$ includes $\sval{4} \in \text{Even}$ and $\sval{7} \in \text{Even}$.
\end{example}

\begin{example}
    In \autoref{fig:running_example_domain}, $\ecdomain$ is the interval lattice. $\phi(\loc{4})$ contains $\sval{4}\in[1,10]$, $\sval{7}=\sval{4} < \sval{6}$, $\sval{8}=\text{True}$, $\sval{7}=\sval{8}$, and $\sval{6}\in[10,10]$, so we can refine $\phi(\loc{4})$ to include $\sval{4}\in[1,9]$.
\end{example}

Incorporating constraints over $\ecdomain$ is 1) similar to how e-class analysis is incorporated in e-graphs \cite{egg, egraphs_plus_ai} and 2) similar to the notion of ``base domains'' from \cite{alien_expressions}. $\eqsat$ can, in addition to performing rewriting and congruence closure, propagate e-class analysis facts. Based on our definition of analysis constraints, all of the requirements given for $\eqsat$ in \autoref{def:eqsat_iter} can remain unchanged. 

In $\join$ states, new symbolic values created for symbolic variables obscure e-class analysis constraints from the preceding abstract stores, so we redefine the auxiliary $\psi$ used in \autoref{def:abstract_transformers}:

\begin{definition}[$\psi$ with E-Class Analysis] $\psi$ incorporates e-class analysis as follows:
\begin{gather*}
        \psi\triangleq\bigwedge\{v_x=v'\ |\ x\in\pvars,v'\in\svals,(s^\#_1=\bot\vee\phi_1\derives\sigma^\#_1(x)=v')\wedge(s^\#_2=\bot\vee\phi_2\derives\sigma^\#_2(x)=v')\}\ \wedge\\
        \bigwedge\{v_x=v_y\ |\ x,y\in\pvars, (s^\#_1=\bot \vee \phi_1\derives\sigma^\#_1(x)=\sigma^\#_1(y))\wedge(s^\#_2=\bot \vee \phi_2\derives\sigma^\#_2(x)=\sigma^\#_2(y))\}\ \wedge\\
        \bigwedge\{v_x\in\alpha_1\sqcup\alpha_2\ |\ x\in\pvars,\alpha_1,\alpha_2\in\ecdomain, (s^\#_1=\bot\vee\phi_1\derives\sigma^\#_1(x)\in\alpha_1)\wedge(s^\#_2=\bot\vee\phi_2\derives\sigma^\#_2(x)\in\alpha_2)\}
\end{gather*}
\end{definition}

The first two conjunctions in $\psi$ are the same as in \autoref{def:abstract_transformers}, while the third is new and joins e-class analysis results. In essence, we join the analysis results from the preceding abstract stores for the joined symbolic values and use the joined results to constrain the new symbolic values.

\subsection{Soundness and Termination}
Due to space constraints, and because the theorem and its proof are a bit technical, we give a proof of soundness of our analysis in \autoref{sec:soundness_proof}. We point out that $\absentry$, $\absassign$, and $\absguard$ are each sound and complete---$\absentry$ and $\absassign$ being complete is similar to the symbolic expression analysis \cite{ssa_translation_ai}, while $\absguard$ being complete is a result of recording the equivalence between the guard condition and its expected value. $\absjoin$ is not complete, which is to be expected, but is also unsound when applied to an arbitrary location and pair of abstract stores, due to deterministically naming symbolic variables. This unsoundness has the same source as in symbolic expression analysis, and the same solution, which is to show that $\abstransfer$ only calls $\absjoin$ when it is sound \cite{ssa_translation_ai}.

We argue that an analysis based on $\abstransfer$ terminates as follows. $\absentry$ is a constant and $\absassign$ and $\absguard$ are just functions of the abstract stores at their predecessors. Thus, termination boils down to if the analysis at join points stabilize. $\derives$ describes a partial order on $\scons$, and we show that $\abstransfer$ is monotonic over $\derives$ in \autoref{sec:dominance_proof}. Thus, if we start the analysis at $[l\in\locs\mapsto\bot]$, repeated applications of $\abstransfer$ will form an ascending chain with respect to $\derives$. There are no infinite ascending chains in $\scons$ (for $\scons$ defined in \autoref{def:symbolic_constraints}), so the constraints in the analysis will eventually stabilize. The variable mappings in abstract stores will also stabilize (see \autoref{sec:dominance_proof}), so an analysis using $\abstransfer$ will terminate. $\eqsat$ and $\abstransfer_{\eqsat}$ are also monotonic, so an analysis using $\abstransfer_{\eqsat}$ will also terminate.

When considering e-class analysis constraints (for $\scons$ defined in \autoref{def:e_class_analysis}), there are now technically infinite ascending chains, even when $\ecdomain$ has no infinite ascending chains. For example, consider $\alpha_1,\alpha_2\in\ecdomain$ where $\alpha_1\sqsubseteq\alpha_2$. Then, $v\in\alpha_1\derives v\in\alpha_1\wedge v\in\alpha_2\derives v\in\alpha_1\derives\ldots$. This example relies on representing conjunctions of analysis constraints for the same symbolic value. However, $\ecdomain$ is a lattice, so we can combine analysis results for the same symbolic value using $\sqcap$. If we assume $\eqsat$ only produces constraints containing a single analysis constraint per symbolic value (using $\sqcap$ to combine analysis results \cite{egg, egraphs_plus_ai}) and $\ecdomain$ contains no infinite ascending chains, then no infinite ascending chains in $\scons$ will be witnessed and the analysis will terminate.

\section{Flow-Sensitive Equality Saturation Analysis}
\label{sec:flow_sensitive}

We now consider how we can implement the constraints component of the CSV domain using e-graphs. We first review how equality constraints and analysis constraints are represented in e-graphs and observe that the transfer functions of the CSV domain correspond to e-graphs operations. Then, we observe a simple relationship among constraints computed by our analysis: the constraints at dominated points derive the constraints at dominating points. This means that the e-graphs at dominated points are refinements of the e-graphs at dominating points---because dominance is a hierarchy, this gives us a hierarchy relationship among our e-graphs. This maps well onto the versioned e-graph data structure, which efficiently represents a hierarchy of e-graphs where children e-graphs automatically inherit constraints from ancestor e-graphs.

\subsection{Representing CSV Abstractions using E-Graphs}
\label{sec:e_graph_per_point}

We use the e-graph data structure to represent constraints from $\scons$. We can give a straightforward correspondence between constraints and e-graphs as follows:

\begin{definition}[Correspondence Between an E-Graph and Equality Constraints] An e-graph and a constraint $\phi \in \scons$ correspond when there is a function $m$ from $\svals$ to e-class IDs where:
    \begin{itemize}
        \item $\phi\derives v_1=v_2\iff \texttt{find}(m(v_1))=\texttt{find}(m(v_2))$.
        \item $\phi\derives v=f(v_1,\ldots,v_k)$ if and only if there is an e-node $n$ where $[n]=m(v)$, the function symbol of $n$ is $f$, and $n_i=m(v_i)$ for $i$ from $1$ to $k$.
        \item $\phi\derives v\in\alpha$ if and only if the e-class analysis for $m(v)$ is $\alpha$.
    \end{itemize}
\end{definition}

The transfer functions from \autoref{sec:domain} each corresponds to operations on e-graphs. $\absentry$ adds constraints equating symbolic values with symbolic variables---symbolic variables are $0$-ary function symbols, so this corresponds to adding e-nodes. $\absassign$ adds constraints via $\text{subst}$, which adds constraints of the form $v=f(v_1\ldots,v_k)$, which corresponds to adding e-nodes. $\absguard$ adds constraints via $\text{subst}$ and adds a constraint equating the condition to the expected value. Both correspond to adding e-nodes and the latter also merges the condition and the expected value. $\absjoin$ adds constraints equating symbolic values with symbolic variables, which corresponds to adding e-nodes, adds many equality constraints between symbolic values, which correspond to merges, and adds analysis constraints, which corresponds to recording e-class analysis facts. $\absjoin$ also combines constraints using $\sqcup'$, which can be implemented by taking the join of the union-finds \cite{lattice_ufs} and e-class analyses of two e-graphs. 

We can represent elements of the CSV domain as pairs of a map from program variables to e-class IDs and an e-graph. We can implement the flow-sensitive CSV domain by storing an element of the CSV domain, or bottom, per location in a program. $\abstransfer_{\eqsat}$ can be implemented by creating fresh e-graphs at every (reachable) program point simultaneously, since each of its constituent transfer functions and equality saturation can be implemented as operations on e-graphs. Technically, this is all that is required to implement a flow-sensitive equality saturation analysis.

\subsection{Using a Single Versioned E-Graph}
\label{sec:dominance}

The strategy described in \autoref{sec:e_graph_per_point}, while functioning, is certainly not very efficient. For one, a chaotic iteration strategy should be used rather than iterating the flow-sensitive abstraction at each program point simultaneously \cite{chaotic_iteration}. A bigger issue is the requirement that each program point stores independent constraints, and thus independent e-graphs, even when the number of edits made at each program point is small in comparison to the size of the e-graph.

We observe that \emph{versioned e-graphs}, an extension of e-graphs that can store multiple ``versions'' of the congruence relation among e-nodes efficiently \cite{versioned_e_graphs}, can be used to represent a constraint per program point. This is apparent when one views a versioned e-graph like a partially persistent data structure \cite{persistent}---each version starts as a shallow clone of its parent, and then further constraints can be conjoined. The root version is created by $\absentry$. Each $\absassign$ and $\absguard$ call creates a new version, whose parent is the version of the predecessor state, and adds constraints to the new version. However, for $\absjoin$, it is not obvious which version should be the parent. It cannot always be one predecessor, because the join represents a disjunction of constraints of the two predecessors. It could be the root version, but this would require materializing all of the constraints from the disjunction of the predecessors, which loses the efficiency benefit of versioning.

We propose to use the \emph{immediate dominator} of the join state as the parent version in $\absjoin$.

\begin{definition}[Dominance]
    $d\in\domdomain$ is an element of the \emph{dominance domain}, and $\transfer^D$ is the dominance transfer function defined as:
    \begin{gather*}
        \transfer^D(d)(l)\triangleq \begin{cases}
            \{l\} & g(l)=\entry\\
            \{l\} \cup d(l') & g(l)=\assign(l', x, e) \vee g(l)=\guard(l', c, e)\\
            \{l\} \cup (d(l')\cap d(l'')) & g(l)=\join(l', l'')\\
        \end{cases}\\
        \text{dom} \triangleq \text{gfp}(\transfer^D)
    \end{gather*}
    We say that a location $l_D$ \emph{dominates} (is a \emph{dominator} of) $l$ when $l_D\in\text{dom}(l)$.
\end{definition}

\begin{example}[Why the greatest fixpoint?]
    Consider $\locs=\{\loc{0}, \loc{1}, \loc{2}\}$ and $g=[\loc{0}\mapsto\entry, \loc{1}\mapsto\join(\loc{0}, \loc{2}), \loc{2}\mapsto\guard(\loc{1}, c, e)]$ (for some $c\in\cvals$ and $e\in\pexprs$). The greatest fixpoint of $\transfer^D$ will correctly indicate that $\loc{0}$ is a dominator of $\loc{1}$ and $\loc{2}$, while the least fixpoint will not.
\end{example}

This fixpoint definition of dominance is standard \cite{dragon_book} and is better suited for proving the following theorem than the usual path-based definition.

\begin{theorem}[Dominated Points Entail Dominating Points]
\label{theorem:main}
    Let ${\abstransfer_{\eqsat}}_0\triangleq[l\in\locs\rightarrow\bot]$ and ${\abstransfer_{\eqsat}}_{n+1}\triangleq{\abstransfer_{\eqsat}}({\abstransfer_{\eqsat}}_n)$. Then, for all $n\in\mathbb{N}$ and $l,l_D\in\locs$, if $l_D\in\text{dom}(l)$, then ${\abstransfer_{\eqsat}}_n(l)\derives{\abstransfer_{\eqsat}}_n(l_D)$.
\end{theorem}

Due to space constraints, we give a proof in \autoref{sec:dominance_proof}. Intuitively, this theorem states that the constraints found at dominating points are an over-approximation of the constraints that the analysis will find at dominated points. Thus, we can always copy constraints from dominating points into the abstractions of dominated points and the analysis result will still be sound. With \autoref{theorem:main}, we can pick any dominator of a location $l$ to make a shallow clone of a version from. We want to pick the location that has the most constraints, which corresponds to the point that is ``farthest down'' in the domination relation. This is captured by \emph{immediate dominance}.

\begin{definition}[Immediate Dominance] For $g \in \locs \rightarrow \states$, $l \in \locs$ \emph{immediately dominates} $l' \in \locs$ if $l$ dominates $l'$, $l \ne l'$, and there is no $l''$ that is dominated by $l$, dominates $l'$, and is neither $l$ nor $l'$.
\end{definition}

Each location (other than $\loc{0}$) has a single immediate dominator---this is because domination is a hierarchy relation \cite{dragon_book}. Thus, when visiting any location other than $\loc{0}$ (not just join points), we create a new version whose parent is the version of the immediate dominator of the location.

\section{A Practical Implementation of Equality Saturation Analysis}
\label{sec:implementation}

In this section, we describe an implementation of equality saturation as an abstract interpretation. The ``global'' iteration corresponding to $\abstransfer$ is implemented relatively separately from the ``local'' iteration corresponding to $\eqsat$. We describe an \emph{incremental} implementation of equality saturation---each call to $\eqsat$ should only consider rule applications made possible by new additions to constraints by $\abstransfer$. Using a versioned e-graph makes this trickier---relational e-matching, a key technique that makes equality saturation incremental in egglog \cite{relational_e_matching, egglog}, has not been previously applied to versioned e-graphs, and prior work on versioned (or contextual / colored) e-graphs do not consider incrementality. In \autoref{sec:relational_versioned_e_matching}, we describe how we perform relational e-matching on versioned e-graphs by separating the relational and in-memory representations of the e-graph, and in \autoref{sec:incremental_versioned_eqsat} we describe how we make equality saturation incremental.

\subsection{Components}

\paragraph{Abstract Interpreter} The primary driver of the implementation is the abstract interpreter over imperative programs. We integrate other analyses as e-class analyses, which operate over symbolic values---thus, the CSV domain is the only domain that interacts directly with the original program. We use chaotic iteration, and in particular the recursive strategy \cite{chaotic_iteration}, to, one-at-a-time, visit each location in the program. 
Constraints are created in a fresh version whose parent is the immediate dominator of the visited location. After creating new constraints, each transfer function runs equality saturation in the created version.
To support incrementality, our abstract interpreter explicitly switches a ``current version'' of the versioned e-graph whenever a location is visited.

\paragraph{Rule Compiler} We adopt a common strategy in rewriting-based optimization systems \cite{egglog, isle_2023}, which is to write rules in a declarative domain specific language and interpret or compile the rules. Conceptually, our language is very similar to egglog, except that it is only for specifying rules (the egglog language also supports defining terms, specifying scheduling strategies, extraction, etc.). The main differences worth mentioning are 1) rules are statically compiled to Rust code, similarly to Oatlog \cite{oatlog}, and 2) there is an explicit \texttt{contradiction} term that can appear on the right-hand side of a rule---when evaluated, the current version is marked as containing a contradiction. This is the mechanism by which we can refine an abstract store in $\Sigma^\#$ to $\bot$. Note that this refinement is performed with declarative rules just like rewrites or analysis propagation. This is because the rules for finding contradictions depend on the function symbols and analysis domains used, just like rewrites and analysis propagation. This is not a common operation in e-graph implementations, because contradictions usually imply a bug in the rule set, where-as in our use case a contradiction in a single version just means that the corresponding location is unreachable.

\paragraph{Versioned E-Graph} We implement an e-graph data structure that is similar to versioned e-graphs \cite{versioned_e_graphs}. In particular, there is a global hash-cons that interns e-nodes to e-class IDs. Unlike in normal e-graphs, the hash-cons does not map all e-nodes to canonical e-class IDs and it stores e-nodes that are not necessarily canonical. This is because when there are multiple versions, an e-class ID may be canonical in one version but not another. Since the hash-cons is shared among versions, it must store all e-nodes ever created and map them to the original e-class ID they were created with.

The design of our versioned e-graph data structure is heavily influenced by its use in an abstract interpreter. We use a \emph{layered} union find strategy, which is more similar to colored e-graphs \cite{colored_egraphs, easter_egg}, rather than a \emph{versioned} union find \cite{versioned_e_graphs}. Layered union finds are simpler than versioned union finds, but sacrifice the ability to propagate equalities learned in parent versions to already existing child versions. This is possible because our abstract interpreter visits locations one-at-a-time, due to chaotic iteration. We create a new version for a location every time it is visited and immediately run equality saturation on it---we never switch back to an existing version to discover more equalities.
To support relational versioned e-matching and incremental versioned equality saturation, our versioned e-graph is stateful---specifically, it has a notion of the ``current'' version. Switching the current version has a cost proportional to the distance between the old and new current versions in the version hierarchy (see \autoref{sec:incremental_versioned_eqsat}). Whenever the abstract interpreter creates a new version, it explicitly switches the current version to the newly created version. We only ever store the relational representation of the e-graph at the current version (see \autoref{sec:relational_versioned_e_matching})---this is possible because our abstract interpreter visits locations one-at-a-time.

\subsection{Relational Versioned E-Matching}
\label{sec:relational_versioned_e_matching}

Relational e-matching is a technique for making e-matching more efficient \cite{relational_e_matching} and incremental \cite{egglog}. Relational e-matching requires viewing an e-graph as a relational database. 
Specifically, each e-node corresponds to a tuple in some relation, where the relation is identified by the e-node's function symbol: an e-node $f(a, b)$ in e-class $c$
 is stored as the tuple $(c, a, b)$ in the $f$ table.
The original relational e-matching work built indices over this implicit relational representation from e-graphs stored in the egg library \cite{relational_e_matching} while egglog stores e-graphs as database tables in memory. The latter approach works when there is one union-find that unambiguously defines canonicity of e-class IDs. However, in versioned e-graphs, there are multiple versions and e-class IDs may be canonical in some versions but not others. This means that e-matching must be version specific \cite{versioned_e_graphs}, which means the relational representation of a versioned e-graph must be version specific. Thus, we use a dual representation approach (like \cite{relational_e_matching}) where we simultaneously store 1. a versioned e-graph and 2. a relational representation of the \emph{current version} of the e-graph. When building the relational representation for the current version, we 1. only add e-nodes if all of their inputs are canonical e-class IDs in the current version and 2. canonicalize the root e-class ID in the current version. We store relations using trie-based indices that can be used in a worst-case optimal join algorithm \cite{wcoj}, where the query plan is determined by the rule compiler.

\subsection{Incremental Versioned Equality Saturation}
\label{sec:incremental_versioned_eqsat}

Prior work has explored how to make multiple iterations of equality saturation \emph{incremental}---each iteration only fires rules that could not have fired during the previous iteration \cite{egglog}. In egglog, this is accomplished by using \emph{semi-naive evaluation} \cite{seminaive} to produce fewer matches. A usual assumption of semi-naive evaluation is that each iteration strictly learns new facts (in egglog, this corresponds to creating new e-nodes and discovering new unions). However, when we switch between versions in a versioned e-graph, the implicit relational representation may \emph{forget} facts (for example, a union in a child version will be forgotten when switching to a parent version). 

Another question is how can we incrementally maintain the trie-based indices that store the relational representation of the e-graph? In egglog, these indices are rebuilt each iteration of equality saturation. This is acceptable when the number of iterations of equality saturation is small. However, for equality saturation as an abstract interpretation, there may be several iterations of equality saturation \emph{per transfer function invocation}. Worse yet, while tries in relational versioned e-matching store a subset of e-nodes in the hash-cons (only those that are canonical in the current version), rebuilding the tries from scratch requires iterating over all the e-nodes in the hash-cons. We instead want to incrementally maintain the tries when 1) equality saturation edits the implicit relations and 2) switching the current version changes the implicit relations.

We solve both of these issues to make versioned equality saturation incremental. A common prerequisite is to restrict how the ``current'' version of the versioned e-graph can be changed. Specifically, we support two operations that switch the current version: switching to the parent of the current version (pop) and switching to a child of the current version (push). To switch from some source version to some destination version, we first find the least common ancestor (LCA) of the versions in the version hierarchy, then pop the current version until we reach the LCA, and then push versions until reaching the destination. This operation takes time proportional to the distance between the versions in the hierarchy. Thus, while any chaotic iteration can be used to implement our analysis, different visit orders induce different amounts of traversals.

\paragraph{Semi-naive Evaluation}
To support semi-naive evaluation, we store a ``delta'' set of e-class IDs\footnote{We can get away with storing a delta set of e-class IDs rather than tuples because each (potentially non-canonical) e-class ID corresponds to at most one tuple in the e-node relations.}. Intuitively, e-class IDs are added into the delta set when their corresponding tuples in the relations change. Each conjunctive query generated from the rule set is modified (and duplicated) to only match when at least one matched tuple corresponds to an e-class ID in the delta set \cite{egglog}.

We enforce that the delta set is empty when switching versions. If saturation is not reached, we explicitly clear the delta set before switching versions. This focuses rewriting on what can be learned in the current version that could not be learned in the parent version. Often, equality saturation will not terminate due to ``explosive'' rules, such as associativity and commutativity rules \cite{ac, ac_eqsat, emt, semi-persistent-ac-canon-leapfrog}. Intuitively, exploring these rules to their full extent is probably less important for the analysis than exploring new consequences found in future versions. Based on this intuition, we limit the amount of rules that can fire on a per-version, rather than global, basis in our implementation.

Naively, we can add e-class IDs to the delta set when 1) adding a new e-node into the hash-cons, in which case the new e-class ID is added, and 2) when unioning two e-class IDs, in which case all the e-class IDs whose canonical representative just changed are added. The first point accounts for new e-nodes corresponding to new tuples in the relations, while the second point accounts for the root e-class ID column of some tuples changing after a union. While this strategy works in non-versioned equality saturation, it will potentially miss matches after switching versions.

\begin{example}
    Consider an empty versioned e-graph at some current version. After adding $\sval{1}=1$ and $\sval{2}=\sval{1}+\sval{1}$, $\sval{1}$ and $\sval{2}$ are added into the delta set. Constant folding will discover $\sval{3}=2$ and $\sval{2}=\sval{3}$. Then, we create a sibling version of the current version and switch to it---the union between $\sval{2}$ and $\sval{3}$ has been forgotten. If we re-add $\sval{1}=1$ and $\sval{2}=\sval{1}+\sval{1}$, $\sval{1}$ and $\sval{2}$ are \emph{not} be added to the delta set, since they are already in the global hash-cons, so $\sval{2}=\sval{3}$ will not be discovered again.
\end{example}

When switching versions, we need to be able to re-add certain e-class IDs into the delta set. To this end, we record the e-class IDs that were added into the delta set per version (which we call the ``examined'' IDs of that version). Then, we keep track of a ``previously examined'' set---when popping a version, we add all of its examined IDs into the set, and when pushing a version, we remove all of its examined IDs from the set. Finally, when adding an e-node, it is considered new (and thus added to the delta set \emph{and the examined IDs of the current version}) if it is not in the hash-cons \emph{or} if its e-class ID is in the previously examined set (in which case the e-class ID is removed from the set).

\paragraph{Incremental Trie Maintenance}
We use tries to store our relational representation. Our task is to incrementally edit the tries as the versioned e-graph is updated (either due to basic e-graph operations or switching the current version). We factor all the necessary edits into three kinds:

\begin{enumerate}
    \item When a new e-node is added into the e-graph, its corresponding tuple (its fresh root e-class ID and its inputs) is added to the relation corresponding to the e-node's function symbol.
    \item When a union is added between two previously canonical e-class IDs (either due to a union from equality saturation \emph{or} from pushing a version), any tuple whose root ID is the newly non-canonical e-class ID is removed and re-added with its new root e-class ID and all user e-nodes of the newly non-canonical e-class ID are removed.
    \item When a union is removed, due to popping a version, any tuple whose root ID should now be the newly canonical e-class ID is removed and re-added with its new root e-class ID and all user e-nodes of the newly canonical e-class ID that are now canonical are added.
\end{enumerate}

The set of unions that need to be added or removed when pushing or popping a version, respectively, is easy to fetch due to our layered union find structure. Each layer stores unions over canonical e-class IDs from the parent layer as a sparse map, where only mappings from non-canonical e-class IDs are explicitly stored (any missing entry corresponds to a canonical e-class ID which maps to itself), so the set of unions can be found simply by iterating the map.

\section{Examples and Evaluation}
\label{sec:examples_and_evaluation}

In this section, we describe how our analysis applies to some example programs. We implement our analysis in a Rust prototype and evaluate this prototype on randomly generated programs, both to check its soundness and to characterize its performance empirically. All wall clock time measurements are averages of 5 runs. All experiments were run on a standard laptop (Intel Core Ultra 7 155H @ 1.4 GHz w/ 32GB LPDDR5). We answer the following research questions:

\begin{enumerate}
    \item Can our analysis achieve results that require rewriting, optimism, and flow-sensitivity?
    \item How does analysis time scale on randomly generated programs relative to program size?
    \item How does analysis time scale on randomly generated programs with varying version depths?
\end{enumerate}

We will show that the answers to these questions are yes, roughly linearly, and roughly linearly.

\subsection{Example Programs}

\begin{figure}[t]
    \centering
    \begin{subfigure}[c]{0.56\textwidth}
    \centering
    \begin{tikzpicture}
        \graph[no placement, nodes={draw,thick}] {
            l0[as=$\entry$,at={(0,0)},label={[yshift=-6pt]right:\loc{0}}];
            l1[as={$x:=y$},at={(0,-0.75)},label={[yshift=-6pt]right:\loc{1}}];
            l2[as=$\join$,at={(0,-1.5)},label={[yshift=-6pt]right:\loc{2}}];
            l3[as=$\guard\ x\ne42$,at={(0,-2.25)},label={[yshift=-6pt]right:\loc{3}}];
            l4[as=$\guard\ \text{not}\ x-y\ne0$,at={(3.5,-2.25)},label={[yshift=-6pt]right:\loc{4}}];
            l5[as={$x:=x+1$},at={(3.5,-3)},label={[yshift=-6pt]right:\loc{5}}];
            l6[as=$\guard\ x-y\ne0$,at={(0,-3)},label={[yshift=-6pt]right:\loc{6}}];
            l7[as=$\join$,at={(0,-3.75)},label={[yshift=-6pt]right:\loc{7}}];
            l8[as={$y:=y+1$},at={(0,-4.5)},label={[yshift=-6pt]right:\loc{8}}];
            l9[as=$\guard\ \text{not}\ x\ne42$,at={(3.5,-1.5)},label={[yshift=-6pt]right:\loc{9}}];

            l0->[thick]l1;
            l1->[thick]l2;
            l4->[thick]l5;
            l6->[thick]l7;
            l7->[thick]l8;
        };
        \draw[->,thick] (l2.south -| l3) -- (l3);
        \draw[->,thick] (l3) -- (l4);
        \draw[->,thick] (l3) -- (l6);
        \draw[->,thick,rounded corners] (l5.south) |- (l7.east);
        \path (l8.west) ++(-0.7,0) coordinate (back);
        \draw[->,thick,rounded corners] (l8.west) -- (l8.west -| back) |- (l2.west);
        \draw[->,thick,rounded corners] (l2.east) -- (l9.west);
    \end{tikzpicture}
    \caption{The goal is to find $y=42$ at $\loc{9}$, which requires equating $\svar{x}{2}$ and $\svar{y}{2}$, showing that $\loc{6}$ is unreachable, and flow-sensitive reasoning to determine that $x = y = 42$ at $\loc{9}$.}
    \label{fig:example1}
    \end{subfigure}
    \hfill
    \begin{subfigure}[c]{0.42\textwidth}
    \centering
    \begin{tikzpicture}
        \graph[no placement, nodes={draw,thick}] {
            l0[as=$\entry$,at={(0,0)},label={[yshift=-6pt]right:\loc{0}}];
            l1[as={$p:=x+y$},at={(0,-0.75)},label={[yshift=-6pt]right:\loc{1}}];
            l2[as={$t:=2*x)$},at={(0,-1.5)},label={[yshift=-6pt]right:\loc{2}}];
            l3[as=$\guard\ \text{not}\ x\ne y$,at={(-1.5,-2.25)},label={[yshift=-6pt]right:\loc{3}}];
            l5[as=$\guard\ x\ne y$,at={(1.5,-2.25)},label={[yshift=-6pt]right:\loc{5}}];
            l4[as={$z:=t$},at={(-1.5,-3)},label={[yshift=-6pt]right:\loc{4}}];
            l6[as={$z:=p$},at={(1.5,-3)},label={[yshift=-6pt]right:\loc{6}}];
            l7[as=$\join$,at={(0,-3.75)},label={[yshift=-6pt]right:\loc{7}}];

            l0->[thick]l1;
            l1->[thick]l2;
        };
        \draw[->,thick,rounded corners] (l2) -| (l3);
        \draw[->,thick,rounded corners] (l2) -| (l5);
        \draw[->,thick] (l3.south -| l4) -- (l4);
        \draw[->,thick] (l5.south -| l6) -- (l6);
        \draw[->,thick,rounded corners] (l4.south) |- (l7.west);
        \draw[->,thick,rounded corners] (l6.south) |- (l7.east);
    \end{tikzpicture}
    \caption{The goal is to find $z = \svar{x}{0}+\svar{y}{0}$ at $\loc{7}$, which requires flow-sensitive rewriting to equate $2*\svar{x}{0}$ and $\svar{x}{0}+\svar{y}{0}$ at $\loc{3}$ and observing that $z$ is equal to $\svar{x}{0}+\svar{y}{0}$ in both predecessors of $\loc{7}$.}
    \label{fig:example2}
    \end{subfigure}
    \caption{Example programs to analyze, shown as control flow graphs.}
\end{figure}

The first example program is shown in \autoref{fig:example1}. This program increments $x$ and $y$ until $x=42$. The goal is to determine that $y=42$ after the loop exits. This example requires optimistic reasoning because the increment to $x$ is conditioned on $x-y\ne0$ being false (which is the loop invariant we want to prove), rewriting to simplify the branch conditions given $x_{\textcolor{location}{2}}=y_{\textcolor{location}{2}}$, and flow-sensitive reasoning to use the condition at $\loc{9}$ to find $y=x=42$. The second example program is shown in \autoref{fig:example2}. This program computes $x+y$ in two ways, the first directly and the second by computing $2*x$ when $x=y$. The goal is to show that these two ways are equal and to determine that $z=x+y$ at $\loc{7}$. This example requires rewriting to show that $2*x=x+x$ and flow-sensitive reasoning to show $x+x=x+y$ at $\loc{3}$. We show the detailed analysis results for these programs in \autoref{sec:results_on_example_programs}.

\subsection{Evaluation on Randomly Generated Programs}

\begin{figure}[t]
\begin{subfigure}[t]{0.48\textwidth}
    \centering
    \includegraphics[width=\textwidth]{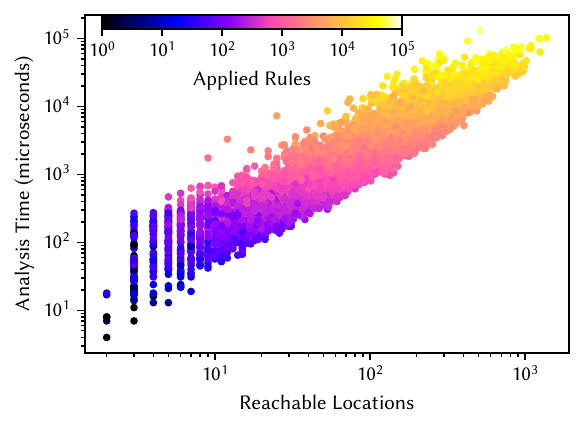}
    \caption{Scatter plot of analysis time (microseconds) vs. program size (locations found reachable by analysis).}
    \label{fig:scatter_plot}
\end{subfigure}
\hfill
\begin{subfigure}[t]{0.48\textwidth}
    \centering
    \includegraphics[width=\textwidth]{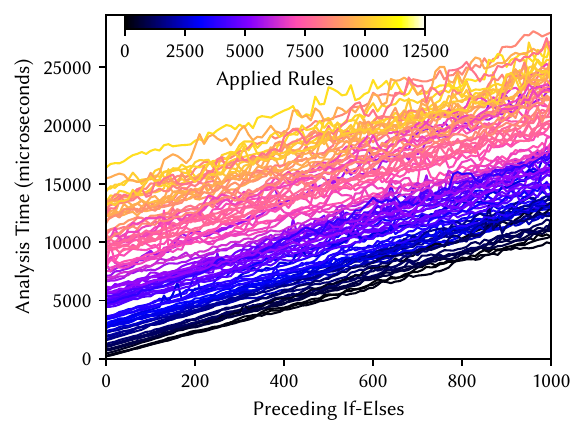}
    \caption{Plot of analysis time (microseconds) vs. number of pre-pended if-else statements.}
    \label{fig:scaling_plot}
\end{subfigure}
    \caption{Evaluation on (two different sets of) randomly generated programs. Color indicates the number of rules applied by $\eqsat$ during equality saturation.
    }
\end{figure}

We randomly generate 10,000 programs and run our prototype on them to check that our analysis is sound and evaluate its performance. The programs use 64-bit integers, booleans, arithmetic operators, and bitwise operators. We use a large rule set, including algebraic rewrites, propagation rules for a known bits and interval\footnote{We use standard widening and narrowing techniques.} e-class analysis, and contradiction rules that fire when two differing constants are shown equal or when e-class analysis derives $\bot$ for a symbolic value.

We check the soundness of an analysis $s^\#$ as follows. First, we run each program in a reference interpreter to get a trace of concrete stores per program location. Then, for each mapping $x\mapsto c$ in a concrete store at location $l$, we check that $s^\#(l)=(\sigma^\#, \phi)$ (it is not $\bot$) and add the constraints $v_c=c$ and $\sigma^\#(x)=v_c$ to $\phi$ and then see if we can derive a contradiction using $\eqsat$. For example, if a trace of the program found that $x\mapsto2$ in some concrete store while $\phi$ contains the constraints $\sigma^\#(x)=v_c$ and $v_c=3$, we will derive a contradiction because $2\ne3$. We find no contradictions across all of the generated programs, in accordance with the soundness proof in \autoref{sec:soundness_proof}.

We report the wall-clock time for performing our analysis on the generated programs, as well as the number of rules applied during equality saturation, in \autoref{fig:scatter_plot}. On the log-log plot shown, the line of best fit has slope $1.19$, meaning the analysis exhibits near-linear scaling with the size of the programs, where we measure the size of a program as the number of locations that are reachable according to our analysis (generated programs have many locations that are unreachable, but these do not take much time to analyze). We limited equality saturation to apply at most 1,000 rules per version. The maximum total number of rules applied in any program was 61,822.

We use the recursive chaotic iteration strategy of Bourdoncle \cite{chaotic_iteration}, as we want to apply equality saturation at each location as few times as possible. We iterate programs in a weak topological order, which decomposes programs into ``components'' and each component roughly corresponds to a loop. A measure of how ``fast'' an analysis converges on a program is the maximum number of times any component needs to be iterated before a fixpoint is reached. Among the generated programs, the average of this measure is $2.7$, the median is $3$, and the maximum is $7$, meaning our analysis converges quickly (similarly to symbolic expressions analysis \cite{ssa_translation_ai}).

\subsection{Scaling with Version Depth}

We also investigate how analysis time scales with the depth of the version hierarchy. Ideally, if no useful information is discovered in a version, the overhead associated with that version should be small. We generate 100 programs that consist of straight-line code (just assign statements) and then prepend some number of ``useless'' if-else statements (these if statements contain nothing in their branches), where this number varies from 0 to 1,000 with an increment of 10 (producing 10,100 total programs). The versions corresponding to the assign statements will be descendants, rather than siblings, of the versions corresponding to the join points of the branches, so these programs will have version hierarchies proportional in depth to the number of branches.

The analysis times for these programs are shown in \autoref{fig:scaling_plot}. Each line corresponds to a single set of assign statements with a varying number of preceding if-else statements. Each line is a single color because the branches do not make any new rule applications possible. The analysis time scale linearly with the number of pre-pended if-else statements and the scaling factor does not depend on the amount of work it takes to analyze the assign statements (the lines have similar slopes).

\section{Related Work}
\label{sec:related_work}

\paragraph{Equality Saturation and Software Compilation}
Equality saturation has been used in several applications that do not require control flow reasoning, such as numerics \cite{herbie, symbolic_regression, megalibm, chassis}, tensor and relational algebra \cite{mcts_tensor, viaduct_he, spores, tensat, felix}, hardware \cite{rover_hw, churchroad, assume, semantic_e_graphs, fungible_memories}, quantum \cite{eqsat_quantum}, and physical design \cite{carpentry, cad}. Some prior works apply equality saturation to software programs, but do not integrate rewriting with control flow reasoning \cite{cranelift, aegraphs_2026, aegraphs, optimism_in_equality_saturation, julia_eqsat}. 
Peggy incorporates structured control flow into a (cyclic) term language called PEGs and modifies control flow with rewrites \cite{e_peg}. Peggy performs neither optimistic nor flow-sensitive reasoning and does not use e-class analysis. Additionally, the semantics of PEGs with nested loops is subtle, which makes some loop optimizations hard to express and makes code generation difficult \cite{peg-cfg}. EGGCC incorporates structured control flow into a term language based on RVSDGs and uses a custom extraction algorithm to enable state reasoning inside e-graphs \cite{2026-oopsla-eggcc, rvsdg}. EGGCC performs optimistic e-class analysis using a technique similar to \cite{optimism_in_equality_saturation}, but does not perform optimistic rewriting. Slotted and lifting e-graphs incorporate support for binders \cite{slotted, lifting}. A common trend among these works is to incorporate reasoning about control flow, binders, effects, and other facets of software compilation into the e-graph data structure (except for Cranelift, see below). In this work, we explore an alternate approach where we use e-graphs as a reasoning device for symbolic values and we abstractly interpret program expressions into the e-graph.

\paragraph{Extensions to E-Graphs}
Many extensions of equality saturation amount to ``baking in'' \cite{omelets_need_onions} reasoning capabilities into the e-graph (sometimes referred to as ``e-graphs modulo theories'' \cite{emt}). Some examples include e-class analysis \cite{egg, egraphs_plus_ai}, general relations \cite{egglog, eqlog}, cyclic terms \cite{co_egraphs, e_peg}, optimistic analysis \cite{optimism_in_equality_saturation}, canonization of associative and commutative operators \cite{ac_eqsat, semi-persistent-ac-canon-leapfrog, emt}, bit-level reasoning \cite{semantic_e_graphs}, dis-equality \cite{dis_equality_graphs}, binders \cite{lifting, slotted}, and contextual reasoning \cite{contextual_eqsat, colored_egraphs, easter_egg, versioned_e_graphs}. 

The most important of these for our use case is contextual reasoning because we want to leverage guard conditions. Our implementation is most similar to versioned e-graphs \cite{versioned_e_graphs}, except that we use a simpler layered union find because we only ever modify leaf versions and thus do not need to propagate any new equalities from parent to child versions. We effectively treat versioned e-graphs like a partially persistent data structure \cite{persistent}. ROVER uses ``assume'' nodes to track uses of values where a condition is true, which enables contextual reasoning without modifying the e-graph data structure \cite{assume}. Each work explores different mechanisms for choosing assumptions---the colored e-graphs work relied on a theorem prover to direct the creation of colors \cite{easter_egg} and in one case study ROVER relied on a manually inserted multiplexer to seed reasoning by cases \cite{assume}. No prior work has used dominance in a control flow graph to structure assumptions in a contextual e-graph.

\paragraph{Abstract Interpretation with Symbolic Domains} Many domains represent variables using symbolic information. The symbolic expression domain abstracts each variable with a symbolic expression \cite{ssa_translation_ai}---at control flow join points, when two differing symbolic expressions are joined, an opaque symbolic variable is created. The ``compiling with abstract interpretation'' approach takes this idea further to perform some program transformations during analysis (as well as incorporate standard numerical domains on the generated program) \cite{compiling_with_ai}. We effectively show that equality saturation can be incorporated into a compiling with abstract interpretation style system. 

The congruence closure domain similarly uses e-graphs to track equalities over symbolic values, though a concrete implementation is not described \cite{alien_expressions}. The ``base domains'' that are used in the congruence closure domain are analogous to e-class analysis. The combination of rewriting and e-class analysis during equality saturation achieves an ad-hoc combination of analyses when different e-nodes in the same e-class combine analysis results---similar in spirit to \citet{analyses_plus_transformations}.

Open lattices are a kind of domain where different abstractions are stored for different variables, but those abstractions refer to symbolic values in a shared symbolic valuation \cite{aadt}. The CSV domain follows this formula---variables map into symbolic values and those symbolic values are modeled by a shared constraint. The equalities stored in the CSV domain can be viewed as constraints among non-relational analyses---e-class analysis is then a form of constraint propagation \cite{labeled_union_find}.

\paragraph{Global Value Numbering} Propagating congruence closure in an e-graph is similar to \emph{global value numbering} (GVN), which is an optimization that finds equalities between variables in a program \cite{gvn}. The concept of a ``value number'' in GVN is similar to symbolic values in this work and ``e-class IDs'' in e-graph parlance \cite{egg}. The hash-cons component of an e-graph directly implements the hash-based variant of GVN \cite{hash-gvn}. There is also a partition refinement variant of GVN that is more akin to an optimistic analysis \cite{gvn}. These two variants can be combined \cite{scc_gvn}---these variants all operate on a program after SSA translation. Symbolic expression analysis, and our analysis as well, performs global value numbering at the same time as SSA translation, rather than after \cite{ssa_translation_ai}.
Rewriting can be integrated into GVN to make discovering equalities more likely. This is how equality saturation works in Cranelift---the ``ægraph'' data structure replaces the hash-cons and rewrites are applied eagerly \cite{aegraphs, aegraphs_2026}. In comparison to Cranelift, this work 1) presents an abstract interpretation based formalization, 2) incorporates other analyses via a logical product 3) replaces the ægraph with a versioned e-graph, and 4) performs optimistic and flow-sensitive analysis.

\section{Conclusion}
\label{sec:conclusion}
Equality saturation as an abstract interpretation sits at the center of two recent lines of work. The first is the proliferation of equality saturation into many program optimization tasks. Despite recent attention, equality saturation has not broken into the mainstream of general purpose software compilers. 
The second is the articulation of compilation with abstract interpretation, which formalizes compiler transformations (such as SSA translation) in the language of abstract interpretation. This paper re-frames equality saturation (including both rewriting and e-class analysis) as an abstract interpretation, giving us a way to apply equality saturation, flow-sensitively, to programs with control flow. We show that versioned e-graphs can be used to represent our domain efficiently---the ``right'' version hierarchy for our analysis is dominance. We describe a relational and incremental versioned equality saturation which makes our analysis practical. We hope that this work is a step towards integrating equality saturation into real software compilers.

Our approach is highly compatible with the general approach of ``compiling with abstract interpretation''. Although not described in this paper, our implementation generates a new SSA program from the CSV domain, similarly to \cite{ssa_translation_ai}, and performs simple control flow simplifications \cite{compiling_with_ai}. This program uses symbolic values, which represent equivalence classes of symbolic expressions---this may aid analysis precision, especially in challenging domains like binary analysis. For the compilation use-case, an important next step is generating code from a SSA program using symbolic values. Extraction is a challenging problem in term languages \cite{2026-oopsla-eggcc, egg, smoothe, eboost, treewidth-extract}, but for imperative programs there is the additional complication of scheduling (the best e-node to extract from an e-class may depend on where this value is scheduled \emph{or even where other values are scheduled}).

\begin{acks}
We are very grateful for feedback on this paper from Alex Teiche, Sarah Morin, Craig Liu, and David Cao. We are also very grateful for insightful discussions with Jay Lee, Justin Lubin, Roland Leißa, and Dorian Lesbre.
\end{acks}

\section*{AI Use Statement}
No generative AI tools were used in the creation of the paper writing, the proofs, or the artifact.

\bibliographystyle{ACM-Reference-Format}
\bibliography{sample-base}

\clearpage
\appendix

\section{Soundness Properties}
\label{sec:soundness_proof}

We begin by showing that each of $\absentry$, $\absassign$, $\absguard$, are sound and complete. We then characterize when $\absjoin$ is sound (though incomplete). Finally, we show that $\abstransfer$ and $\abstransfer_{\eqsat}$ are sound. We fix a program with locations $\locs$ and graph $g \in \locs \rightarrow \states$.

\subsection{Soundness and Completeness of $\absentry$, $\absassign$, and $\absguard$}

We use $\mathbb{\Sigma}_l(S)\triangleq\{\Sigma\ |\ (l, \Sigma)\in S\}$ in our theorems to get the set of concrete stores at a location $l$.

\begin{lemma}[Soundness and Completeness of $\absentry$]
\label{lemma:sound_complete_entry}
    $\forall S\in\mathcal{P}(\concretedomain), \mathbb{\Sigma}_{\loc{0}}(\transfer(S)) = \gamma_{\Sigma^\#}(\absentry)$.
\end{lemma}

\begin{proof}
    By definition of $\absentry$, $\gamma_{\Sigma^\#}$, $\transfer$, and the interpretation of symbolic variables.
\end{proof}

For $\absassign$ and $\absguard$, we use a result of $\subst$:

\begin{lemma}[$\subst$ Mirrors Expression Evaluation]
\label{lemma:subst}
    Let $\sigma\in\Sigma$ and $(\sigma^\#, \phi)\in\Sigma^\#$ where $\gamma_{\Sigma^\#}(\sigma^\#, \phi)=\sigma$, $e \in \pexprs$, and $v,\phi'=\subst(e)(\sigma^\#)$. Then:
    \begin{enumerate}
        \item $\gamma_{\Sigma^\#}(\sigma^\#, \phi)=\gamma_{\Sigma^\#}(\sigma^\#, \phi\wedge\phi')$.
        \item $\forall \model\in\models, \model\entails \phi\wedge\phi' \implies \model(v) = \denote{e}(\model\circ\sigma^\#)$.
    \end{enumerate}
\end{lemma}

\begin{proof}
    The first result follows from $\subst$ only introducing constraints that equate determined symbolic values with function applications of symbolic values, so the modeling of symbolic values in the image of $\sigma^\#$ is unchanged. The second follows by structural induction on $e$:
    \begin{itemize}
        \item If $e$ is a program variable $x$ then $\denote{e}(\model\circ\sigma^\#)=\model(\sigma^\#(x))$, and $\sigma^\#(x)=v$ by the definition of $\subst$.
        \item If $e$ is an application $f(e^k)$, $v_i, \phi_i=\subst(e_i)(\sigma^\#)$, and $\model(v_i)=\denote{e_i}(\model\circ\sigma^\#)$ for all $i$ from $1$ to $k$, then $\phi'=(v=f(v_1,\ldots,v_k))\wedge\bigwedge_i\phi_i$ by the definition of $\subst$, so by assumption $\model(v)=f(\model(v_1),\ldots,\model(v_k))=f(\denote{e_1}(\model\circ\sigma^\#),\ldots,\denote{e_k}(\model\circ\sigma^\#))=\denote{e}(\model\circ\sigma^\#)$.
    \end{itemize}
\end{proof}

\begin{lemma}[Soundness and Completeness of $\absassign$]
\label{lemma:sound_complete_assign}
    Let $s^\#\in\flowdomain$ and $l\in\locs$ so that $g(l)=\assign(l', x, e)$. Then, $\gamma_{\Sigma^\#}(\absassign(s^\#(l'), x, e))=\mathbb{\Sigma}_l(\transfer(\gamma_{\Sigma^\#}(s^\#)))$.
\end{lemma}

\begin{proof}
    By definition of $\absassign$, $\gamma_{\Sigma^\#}$, $\transfer$, and \autoref{lemma:subst}.
\end{proof}

\begin{lemma}[Soundness and Completeness of $\absguard$]
\label{lemma:sound_complete_guard}
    Let $s^\#\in\flowdomain$ and $l\in\locs$ so that $g(l)=\guard(l', c, e)$. Then, $\gamma_{\Sigma^\#}(\absguard(s^\#(l'), c, e))=\mathbb{\Sigma}_l(\transfer(\gamma_{\Sigma^\#}(s^\#)))$.
\end{lemma}

\begin{proof}
    By definition of $\absguard$, $\gamma_{\Sigma^\#}$, $\transfer$, and \autoref{lemma:subst}.
\end{proof}

\subsection{Soundness of $\absjoin$}

$\absjoin$ is not sound when applied to an arbitrary $l\in\locs$ and pair of abstract stores.

\begin{example}
\label{example:unsound_join}
Consider the following example adapted from Lemerre \cite{ssa_translation_ai}:
\begin{itemize}
    \item Fix a $\loc{n}\in\locs$ where $g(\loc{n})=\join(l',l'')$.
    \item $\sigma^\#_1\triangleq[x\mapsto\sval{5}, y\mapsto\sval{2}]$ and $\sigma^\#_2\triangleq[x\mapsto\sval{5}, y\mapsto\sval{3}]$.
    \item $\phi_1\triangleq\sval{1}=1\wedge\sval{2}=2\wedge\sval{3}=3\wedge\sval{4}=\svar{y}{n}\wedge\sval{5}=\sval{1}+\sval{4}$ and $\phi_2\triangleq\phi_1$.
    \item Note that $[x\mapsto1, y\mapsto2]\in\mathbb{\Sigma}_l(\gamma_{\Sigma^\#}(\sigma^\#_1,\phi_1))$ and $[x\mapsto1, y\mapsto3]\in\mathbb{\Sigma}_l(\gamma_{\Sigma^\#}(\sigma^\#_2,\phi_2))$.
    \item $\absjoin(\loc{n}, (\sigma^\#_1, \phi_1), (\sigma^\#_2, \phi_2)) = ([x\mapsto\sval{6}, y\mapsto\sval{7}], \phi_1\wedge\sval{6}=\svar{x}{n}\wedge\sval{7}=\svar{y}{n}\wedge\sval{5}=\sval{6})$.
    \item Neither $[x\mapsto1, y\mapsto2]$ nor $[x\mapsto1, y\mapsto3]$ are in $\gamma_{\Sigma^\#}(\absjoin(\loc{n}, (\sigma^\#_1, \phi_1), (\sigma^\#_2, \phi_2)))$, since in neither concrete store is $x = 1 + y$.
\end{itemize}
\end{example}

The problem is that symbolic variables at $\loc{n}$ appear in both $\phi_1$ and $\phi_2$ while we are evaluating $\absjoin$ at $\loc{n}$, which creates spurious relations. Intuitively, this cannot happen in practice (when used in $\transfer$), because a symbolic variable can only appear in the constraints at locations dominated by the location of the symbolic variable. It cannot be the case that both predecessors of a $\join$ state dominate the state's location, so $\sqcup'$ will filter out non-dominating symbolic variables from the created constraint set. Thus, we prove a soundness theorem with a stronger pre-condition.

\begin{definition}[Occurs] A location $l\in\locs$ \emph{occurs} in a constraint if one of its equalities is $v=x_l$, for some $x_l\in\svars$. A location occurs in $(\sigma^\#,\phi)\in\Sigma^\#$ if it occurs in $\phi$ and no location occurs in $\bot$.
\end{definition}

\begin{lemma}[$\absjoin$ Over-approximates $\cup$]
\label{lemma:join_over_approx_union}
    Let $l\in\locs$ and $s^\#_1, s^\#_2\in\Sigma^\#_\bot$ where $l$ occurs in one of $s^\#_1$ or $s^\#_2$ only if the other is not $\bot$ and $l$ does not occur in it. Then, $\gamma_{\Sigma^\#}(\absjoin(l, s^\#_1, s^\#_2))\supseteq\gamma_{\Sigma^\#}(s^\#_1)\cup\gamma_{\Sigma^\#}(s^\#_2)$.
\end{lemma}

\begin{proof}
    We just argue that $\gamma_{\Sigma^\#}(\absjoin(l, s^\#_1, s^\#_2))\supseteq\gamma_{\Sigma^\#}(s^\#_1)$, and $\gamma_{\Sigma^\#}(\absjoin(l, s^\#_1, s^\#_2))\supseteq\gamma_{\Sigma^\#}(s^\#_2)$ follows by the same logic. If $s^\#_1$ is $\bot$, then $\gamma_{\Sigma^\#}(s^\#_1)=\emptyset$, so the goal holds trivially. Thus, we will focus on the case where $s^\#_1=(\sigma^\#_1, \phi_1)$.

    Let $\sigma^\#,\phi=\absjoin(l, (\sigma^\#_1, \phi_1), s^\#_2)$. We first argue that $\gamma_{\Sigma^\#}(\sigma^\#, \phi)\supseteq\gamma_{\Sigma^\#}(\sigma^\#_1, \phi_1)$. Consider $\model_1\in\models$ where $\model_1\entails\phi_1$. Then, $\model_1\circ\sigma^\#_1\in\gamma_{\Sigma^\#}(\sigma^\#_1, \phi_1)$, and this accounts for all elements of $\gamma_{\Sigma^\#}(\sigma^\#_1, \phi_1)$. We define $\model\in\models$ where $\model\entails\phi$ and $\model\circ\sigma^\#=\model_1\circ\sigma^\#_1$, which will show that $\model_1\circ\sigma^\#_1\in\gamma_{\Sigma^\#}(\sigma^\#, \phi)$. Consider:
    
\begin{gather*}
    \model\triangleq[v\in\svals\mapsto\begin{cases}
        \model_1(\sigma^\#_1(x)) & \text{if}\ \exists x\in\pvars, \sigma^\#(x)=v \\
        \model_1(v) & \text{otherwise}
    \end{cases}]
\end{gather*}

    It is straightforward that $\model\circ\sigma^\#=\model_1\circ\sigma^\#_1$ by the definition of $\model$ (for any symbolic value in the image of $\sigma^\#_1$, $\model$ is defined to give the same concrete value as $\model_1\circ\sigma^\#_1$).
    
    First, consider the case where $s^\#_2=(\sigma^\#_2, \phi_2)$. Since $l$ does not occur in at least one of $\phi_1$ or $\phi_2$, it does not occur in $\phi_1\sqcup'\phi_2$. $\model$ only differs from $\model_1$ for $v\in\svals$ when there is a $x\in\pvars$ such that $\sigma^\#(x)=v$, which constitute fresh symbolic values not appearing in $\phi_1\sqcup'\phi_2$. Thus, $\model\entails\phi_1\sqcup'\phi_2$.

    Second, consider the case where $s^\#_2=\bot$. Then, by assumption $l$ does not occur in $\phi_1$. $\model$ only differs from $\model_1$ for $v\in\svals$ when there is a $x\in\pvars$ such that $\sigma^\#(x)=v$, which constitute fresh symbolic values not appearing in $\phi_1$. Thus, $\model \entails \phi_1$.

    For the constraints of the form $v_x=x_l$ (for $x\in\pvars$), $\model$ satisfies them trivially since symbolic variables may evaluate to any concrete value.

    The constraints in $\psi$ fall into three categories. The first category equates the created symbolic values (those in the image of $\sigma^\#$) with symbolic values that they are equal to in both predecessors. The second category equates created symbolic values corresponding to variables that are equal to each other in both predecessors. The third category constraints the created symbolic values with analysis results from $\ecdomain$, specifically taking the join of the results from the preceding abstract stores. $\model$ assigns values to the created symbolic values by getting the possible values of the program variables from $s^\#_1$ and assigns the rest of the symbolic values the same value that they were assigned to from the predecessor. Thus, all three categories of constraints are satisfied, since they are all derived from constraints that hold in the predecessor.
    
    $\model$ satisfies all of the constraints in $\phi$, so $\model\entails\phi$.
\end{proof}

\begin{lemma}[Soundness of $\absjoin$]
\label{lemma:sound_join}
    Let $s^\#\in\flowdomain$ and $l\in\locs$ such that $g(l)=\join(l', l'')$. If $l$ occurs in one of $s^\#(l')$ or $s^\#(l'')$ only if the other is not $\bot$ and $l$ does not occur in it, then $\gamma_{\Sigma^\#}(\absjoin(l, s^\#(l'), s^\#(l'')))\supseteq\mathbb{\Sigma}_l(\transfer(\gamma_{\Sigma^\#}(s^\#)))$.
\end{lemma}

\begin{proof}
    By definition of $\transfer$ and \autoref{lemma:join_over_approx_union}.
\end{proof}

\subsection{Soundness of $\abstransfer$}

Not every element of $\flowdomain$ will result in sound calls to $\absjoin$ (see \autoref{example:unsound_join}). We consider a restricted subset and show that $\abstransfer$ maps elements of this subset to elements of this subset.

\begin{definition}[Restricted $\flowdomain$]
\label{def:restricted}
    $s^\#\in\flowdomain$ is \emph{restricted for $l\in\locs$} when for any $l_T\in\locs\setminus\{l\}$, if there is an acyclic path from $\loc{0}$ to $l_T$ that contains $l$ in $g$, then $l_T$ does not occur in $s^\#(l)$. $s^\#$ is \emph{restricted} if it is restricted for all locations.
\end{definition}

\begin{theorem}[$\bot$ is Restricted]
\label{theorem:base_case_restricted}
    $[l\in\locs\mapsto\bot]$ is restricted.
\end{theorem}

\begin{proof}
    No location occurs in $\bot$, so the restricted condition is satisfied at every location.
\end{proof}

\begin{theorem}[$\abstransfer$ Preserves Restriction]
\label{theorem:induction_restricted}
    For all restricted $s^\#\in\flowdomain$, $\abstransfer(s^\#)$ is restricted.
\end{theorem}

\begin{proof}
    Consider $l\in\locs$. We match on the definition of $\abstransfer(s^\#)(l)$:
    \begin{itemize}
        \item If $g(l)=\entry$, then the only location that may occur in $\abstransfer(s^\#)(l)$ is $\loc{0}$ (by definition of $\absentry$), so $\abstransfer(s^\#)$ is restricted at $l$.
        \item If $g(l)=\assign(l', x, e)$, then the set of locations occurring in $s^\#(l')$ is the same as in $\abstransfer(s^\#)(l)$ (by definition of $\absassign$). The set of acyclic paths containing $l$ is a strict subset of those containing $l'$, so $\abstransfer(s^\#)$ is restricted at $l$.
        \item If $g(l)=\guard(l', c, e)$, then the goal follows by similar logic as with the $\assign$ case.
        \item If $g(l)=\join(l', l'')\wedge s^\#(l')\ne\bot\wedge s^\#(l'')\ne\bot$, then a location occurs in $\abstransfer(s^\#)(l)$ if and only if it occurs in $s^\#(l')$ and $s^\#(l'')$ or the location is $l$ (by definition of $\absjoin$). Pick an arbitrary acyclic path containing (but not terminated at) $l$ and call its endpoint $l_T$. This path must contain exactly one of $l'$ or $l''$. If it contains $l'$, then $l_T$ must not occur in $s^\#(l')$ (by assumption). Thus, $l_T$ must not occur in $\abstransfer(s^\#)(l)$. The same logic holds if the path contains $l''$, so $\abstransfer(s^\#)$ is restricted at $l$.
        \item If $g(l)=\join(l',l'')\wedge s^\#(l')\ne\bot\wedge s^\#(l'')=\bot$, then the set of locations occurring in $\abstransfer(s^\#)(l)$ is the set of locations occurring in $s^\#(l')$ with the addition of $l$. The set of acyclic paths containing $l$ is not a strict subset of those containing $l'$, but the set of terminators of acyclic paths containing $l$ is a strict subset of those containing $l'$ (in particular, $l$ is not a terminator of any acyclic path containing but not ending at $l$ while it is for $l'$), so $\abstransfer(s^\#)$ is restricted at $l$.
        \item If $g(l)=\join(l',l'')\wedge s^\#(l')=\bot\wedge s^\#(l'')\ne\bot$, then by similar reasoning $\abstransfer(s^\#)$ is restricted at $l$.
    \end{itemize}
    In all cases, $\abstransfer(s^\#)$ is restricted at $l$, for all $l\in\locs$, so $\abstransfer(s^\#)$ is restricted.
\end{proof}

\autoref{theorem:base_case_restricted} and \autoref{theorem:induction_restricted} in combination allow us to compute our analysis by repeated application of $\abstransfer$ beginning at $[l\in\locs\mapsto\bot]$, since restriction is preserved at each step.

\begin{theorem}[Soundness of $\abstransfer$]
\label{theorem:sound_abstransfer}
    For all restricted $s^\#\in\flowdomain$, $\transfer(\gamma(s^\#))\subseteq\gamma(\abstransfer(s^\#))$.
\end{theorem}

\begin{proof}
    Consider a restricted $s^\#\in\flowdomain$---for any $l\in\locs$ where $g(l)=\join(l',l'')$, $l$ will not occur in at least one of $s^\#(l')$ or $s^\#(l'')$ (an acyclic path from $\loc{0}$ to $l$ will contain either $l'$ or $l''$, so \autoref{def:restricted} applies). This means that if $s^\#(l')$ and $s^\#(l'')$ are both not $\bot$, then $\absjoin$ will be sound at $l$, by \autoref{lemma:sound_join}. If both $s^\#(l')$ and $s^\#(l'')$ are $\bot$, then $\absjoin(l, s^\#(l'), s^\#(l''))=\bot$ which is sound, again by \autoref{lemma:sound_join}. Consider the case where exactly one of $s^\#(l')$ and $s^\#(l'')$ is $\bot$---without loss of generality, $s^\#(l'')=\bot$. Then, $l'$ must occur on an acyclic path from $\loc{0}$ to $l$, so \autoref{def:restricted} applies and $\absjoin$ will be sound by \autoref{lemma:sound_join}. Thus, in each application of an abstract transformer in $\abstransfer$, we can use \autoref{lemma:sound_complete_entry}, \autoref{lemma:sound_complete_assign}, \autoref{lemma:sound_complete_guard}, and \autoref{lemma:sound_join} to show soundness.
\end{proof}

\begin{theorem}[Soundness of \upperdomainname{} Analysis] 
\label{theorem:sound_analysis_without_eqsat}
For all restricted $s^\#\in\flowdomain$ that are fixpoints of $\abstransfer$ ($s^\#=\abstransfer(s^\#)$), $\gamma(s^\#)\supseteq \lfp(\transfer)$.
\end{theorem}

\begin{proof}
    Let $\transfer_0\triangleq\emptyset$ and $\transfer_{n+1}\triangleq\transfer(\transfer_n)$. We use induction to show that $\forall n \in \mathbb{N}, \gamma(s^\#)\supseteq \transfer_n$. 
    \begin{itemize}
        \item In the base case, $\gamma(s^\#)\supseteq\emptyset=\transfer_0$.
        \item In the inductive case, given $\gamma(s^\#)\supseteq\transfer_n$, we know by monotonicity of $\transfer$ that $\transfer(\gamma(s^\#))\supseteq\transfer_{n+1}$. Then, we know by \autoref{theorem:sound_abstransfer} that $\gamma(\abstransfer(s^\#))\supseteq\transfer(\gamma(s^\#))\supseteq\transfer_{n+1}$, and by assumption $\gamma(s^\#)=\gamma(\abstransfer(s^\#))\supseteq\transfer(\gamma(s^\#))\supseteq\transfer_{n+1}$.
    \end{itemize}
    For every $(l, \Sigma) \in \lfp(\transfer)$, there is some $n\in\mathbb{N}$ such that $(l, \Sigma) \in \transfer_n$, so $(l, \Sigma)\in\gamma(s^\#)$.
\end{proof}

\subsection{Soundness of $\abstransfer_{\eqsat}$}

Based on the properties of $\eqsat$ given in \autoref{def:eqsat_iter}, we can fairly easily show $\abstransfer_{\eqsat}$ is sound:

\begin{theorem}[$\abstransfer_{\eqsat}$ Preserves Restriction]
\label{theorem:induction_restricted_eqsat}
    For all restricted $s^\#\in\flowdomain$, $\abstransfer_{\eqsat}(s^\#)$ is restricted.
\end{theorem}

\begin{proof}
    $\abstransfer$ preserves restriction and $\eqsat$ does not introduce new symbolic variables in constraints, so it does not add new occurring locations in constraints, so it preserves restriction.
\end{proof}

With \autoref{theorem:induction_restricted_eqsat}, we can compute our analysis by repeated application of $\abstransfer_{\eqsat}$, just like $\abstransfer$.

\begin{theorem}[Soundness of $\abstransfer_{\eqsat}$]
\label{theorem:sound_abstransfer_eqsat}
    For all restricted $s^\#\in\flowdomain$, $\transfer(\gamma(s^\#))\subseteq\gamma(\abstransfer_{\eqsat}(s^\#))$.
\end{theorem}

\begin{proof}
    From \autoref{theorem:sound_abstransfer} we know that $\transfer(\gamma(s^\#))\subseteq\gamma(\abstransfer(s^\#))$. $\eqsat$ preserves models so $\transfer(\gamma(s^\#))\subseteq\gamma(\abstransfer(s^\#))=\gamma(\abstransfer_{\eqsat}(s^\#))$.
\end{proof}

\begin{theorem}[Soundness of \upperdomainname{} Analysis with $\eqsat$] 
\label{theorem:sound_analysis_eqsat}
For all restricted $s^\#\in\flowdomain$ that are fixpoints of $\abstransfer_{\eqsat}$ ($s^\#=\abstransfer_{\eqsat}(s^\#)$), $\gamma(s^\#)\supseteq \lfp(\transfer)$.
\end{theorem}

\begin{proof}
    By the same logic as in the proof of \autoref{theorem:sound_analysis_without_eqsat}, but using \autoref{theorem:sound_abstransfer_eqsat}.
\end{proof}

\section{Dominance Properties}
\label{sec:dominance_proof}

We give a fixpoint-based description of dominance and show that our abstract domain over-approximates dominance---that is, there is a concretization function from our abstract domain to sets of dominating locations and our main transfer functions, $\abstransfer$ and $\abstransfer_{\eqsat}$, over-approximate the dominance transfer function. We fix a program with locations $\locs$ and graph $g \in \locs \rightarrow \states$.

\subsection{Monotonicity and Store-Compatibility}

First, we show that our abstract transfer functions hold a weak form of monotonicity with respect to $\derives$. Specifically, we give a notion of \emph{store-compatibility} that pre-conditions monotonicity.

\begin{definition}[Extended $\derives$]
    We extend $\derives$ to $\Sigma^\#_\bot$ as follows (for all $(\sigma^\#_1,\phi_1),(\sigma^\#_2,\phi_2)\in\Sigma^\#$):
    \begin{gather*}
        (\sigma^\#_1, \phi_1) \derives (\sigma^\#_2, \phi_2) \triangleq \phi_1 \derives \phi_2\quad\bot \derives (\sigma^\#_2, \phi_2)\quad(\sigma^\#_1, \phi_1)\not\derives\bot\quad\bot\derives\bot
    \end{gather*}
    We extend $\derives$ to $\flowdomain$ point-wise. That is, for $s^\#_1,s^\#_2\in\flowdomain$, $s^\#_1\derives s^\#_2\triangleq\forall l\in\locs, s^\#_1(l)\derives s^\#_2(l)$.
\end{definition}

\begin{definition}[Store-Compatibility] We say that $s^\#_1,s^\#_2\in\Sigma^\#_\bot$ are \emph{store-compatible} when either:
\begin{enumerate}
    \item $s^\#_1=\bot$ or $s^\#_2=\bot$.
    \item $s^\#_1=(\sigma^\#_1,\phi_1)$, $s^\#_2=(\sigma^\#_2,\phi_2)$, and $\sigma^\#_1=\sigma^\#_2$.
\end{enumerate}
We extend store compatibility to $\flowdomain$ point-wise. That is, for $s^\#_1,s^\#_2\in\flowdomain$, $s^\#_1$ and $s^\#_2$ are store-compatible when for all $l\in\locs$, $s^\#_1(l)$ and $s^\#_2(l)$ are store-compatible.
\end{definition}

\begin{lemma}[Monotonicity of $\absassign$] Let $s^\#_1,s^\#_2\in\Sigma^\#_\bot$. If $s^\#_1\derives s^\#_2$ and $s^\#_1$ and $s^\#_2$ are store compatible, then for all $x\in\pvars$ and $e\in\pexprs$, $\absassign(s^\#_1, x, e)\derives\absassign(s^\#_2,x,e)$.
\label{lemma:monotonicity_assign}
\end{lemma}

\begin{proof}
    Let $s^\#_1,s^\#_2\in\Sigma^\#_\bot$ such that $s^\#_1\derives s^\#_2$ and $x\in\pvars$ and $e\in\pexprs$. If $s^\#_1=\bot$, then $\absassign(s^\#_1, x, e)=\bot$, so the goal holds. We thus focus on the case where $s^\#_1=(\sigma^\#_1,\phi_1)$, which implies $s^\#_2=(\sigma^\#_2,\phi_2)$. Since $s^\#_1$ and $s^\#_2$ are store-compatible, $\sigma^\#_1=\sigma^\#_2$, and thus the created constraints in $\absassign(s^\#_1,x,e)$ and $\absassign(s^\#_2,x,e)$ (call these $\phi'$) are the same, and thus so are the new variable mappings. Since $\phi_1\derives\phi_2$, $\phi_1\wedge\phi'\derives\phi_2\wedge\phi'$, so $\absassign(s^\#_1, x, e)\derives\absassign(s^\#_2,x,e)$.
\end{proof}

\begin{lemma}[Monotonicity of $\absguard$] Let $s^\#_1,s^\#_2\in\Sigma^\#_\bot$. If $s^\#_1\derives s^\#_2$ and $s^\#_1$ and $s^\#_2$ are store compatible, then for all $c\in\cvals$ and $e\in\pexprs$, $\absguard(s^\#_1, c, e)\derives\absguard(s^\#_2,c,e)$.
\label{lemma:monotonicity_guard}
\end{lemma}

\begin{proof}
    Let $s^\#_1,s^\#_2\in\Sigma^\#_\bot$ such that $s^\#_1\derives s^\#_2$ and $c\in\cvals$ and $e\in\pexprs$. If $s^\#_1=\bot$, then $\absguard(s^\#_1, c, e)=\bot$, so the goal holds. We thus focus on the case where $s^\#_1=(\sigma^\#_1,\phi_1)$, which implies $s^\#_2=(\sigma^\#_2,\phi_2)$. Since $s^\#_1$ and $s^\#_2$ are store-compatible, $\sigma^\#_1=\sigma^\#_2$, and thus the created constraints in $\absguard(s^\#_1,x,e)$ and $\absguard(s^\#_2,c,e)$ (call these $\phi'$) are the same. The new variable mappings are trivially the same since $\absguard$ does not modify it. Since $\phi_1\derives\phi_2$, $\phi_1\wedge\phi'\derives\phi_2\wedge\phi'$, so $\absguard(s^\#_1, c, e)\derives\absguard(s^\#_2,c,e)$.
\end{proof}

\begin{lemma}[Monotonicity of $\absjoin$] Let $s^\#_1, s^\#_2, s^\#_3, s^\#_4\in\Sigma^\#_\bot$. If $s^\#_1\derives s^\#_3$, $s^\#_2\derives s^\#_4$, $s^\#_1$ and $s^\#_3$ are store-compatible, and $s^\#_2$ and $s^\#_4$ are store-compatible, then for all $l\in\locs$, $\absjoin(l, s^\#_1, s^\#_2)\derives\absjoin(l,s^\#_3,s^\#_4)$.
\label{lemma:monotonicity_join}
\end{lemma}

\begin{proof}
    Let $s^\#_1, s^\#_2, s^\#_3, s^\#_4\in\Sigma^\#_\bot$ such that $s^\#_1\derives s^\#_3$ and $s^\#_2\derives s^\#_4$ and $l\in\locs$. If $s^\#_1=\bot$ and $s^\#_2=\bot$, then $\absjoin(l, s^\#_1, s^\#_2)=\bot$, so the goal holds. We thus focus on the case where at least one of $s^\#_1$ or $s^\#_2$ is not bottom. Without loss of generality, let us say that $s^\#_1=(\sigma^\#_1, \phi_1)$, which implies $s^\#_3=(\sigma^\#_3,\phi_3)$. The new variable mappings in $\absjoin(l, s^\#_1, s^\#_2)$ and $\absjoin(l, s^\#_3, s^\#_4)$ are the same by definition, so we just need to show $\derives$ holds between the new constraints. Consider the following three cases:
    \begin{enumerate}
        \item $s^\#_2=s^\#_4=\bot$. $\sigma^\#_1=\sigma^\#_3$, $\phi_1\derives\phi_3$, and the constraints defined in $\psi$ are monotonic with respect to $\phi_1$ and $\phi_3$, so $\absjoin(l, s^\#_1, s^\#_2)\derives\absjoin(l,s^\#_3,s^\#_4)$.
        \item $s^\#_2=\bot$ and $s^\#_4=(\sigma^\#_4,\phi_4)$. $\sigma^\#_1=\sigma^\#_3$, $\phi_1\derives\phi_3$, $\phi_1\derives\phi_3\sqcup'\phi_4$, and the constraints defined in $\psi$ for $\absjoin(l, s^\#_1, s^\#_2)$ will be a subset of those for $\absjoin(l,s^\#_3,s^\#_4)$, so $\absjoin(l, s^\#_1, s^\#_2)\derives\absjoin(l,s^\#_3,s^\#_4)$.
        \item $s^\#_2=(\sigma^\#_2,\phi_2)$ and $s^\#_4=(\sigma^\#_4,\phi_4)$. $\sigma^\#_1=\sigma^\#_3$, $\sigma^\#_2=\sigma^\#_4$, $\phi_1\derives\phi_3$, $\phi_2\derives\phi_4$, $\phi_1\sqcup'\phi_2\derives\phi_3\sqcup'\phi_4$, and the constraints defined in $\psi$ for $\absjoin(l, s^\#_1, s^\#_2)$ will be a subset of those for $\absjoin(l,s^\#_3,s^\#_4)$, so $\absjoin(l, s^\#_1, s^\#_2)\derives\absjoin(l,s^\#_3,s^\#_4)$.
    \end{enumerate}
    By assumption, it cannot be that $s^\#_2\ne\bot$ and $s^\#_4=\bot$, so in all cases $\absjoin(l, s^\#_1, s^\#_2)\derives\absjoin(l,s^\#_3,s^\#_4)$.
\end{proof}

\begin{lemma}[Monotonicity of $\abstransfer$]
\label{lemma:monotonicity_abstransfer}
    Let $s^\#_1,s^\#_2\in\flowdomain$. If $s^\#_1\derives s^\#_2$ and $s^\#_1$ and $s^\#_2$ are store-compatible, then $\abstransfer(s^\#_1)\derives\abstransfer(s^\#_2)$.
\end{lemma}

\begin{proof}
    By definition of $\abstransfer$, \autoref{lemma:monotonicity_assign}, \autoref{lemma:monotonicity_guard}, and \autoref{lemma:monotonicity_join}.
\end{proof}

\begin{lemma}[Monotonicity of $\abstransfer_{\eqsat}$]
\label{lemma:monotonicity_abstransfer_eqsat}
    Let $s^\#_1,s^\#_2\in\flowdomain$. If $s^\#_1\derives s^\#_2$ and $s^\#_1$ and $s^\#_2$ are store-compatible, then $\abstransfer_{\eqsat}(s^\#_1)\derives\abstransfer_{\eqsat}(s^\#_2)$.
\end{lemma}

\begin{proof}
    By definition of $\abstransfer_{\eqsat}$, \autoref{lemma:monotonicity_abstransfer}, and monotonicity of $\eqsat$.
\end{proof}

We also need to show that $\abstransfer$ and $\abstransfer_{\eqsat}$ ``preserve'' store-compatibility.

\begin{lemma}[$\abstransfer$ Preserves Store-Compatibility]
\label{lemma:abstransfer_preserves_store_compatibility}
    Let $s^\#\in\flowdomain$. If $s^\#$ and $\abstransfer(s^\#)$ are store-compatible, then $\abstransfer(s^\#)$ and $\abstransfer(\abstransfer(s^\#))$ are store-compatible.
\end{lemma}

\begin{proof}
    Fix an arbitrary $l\in\locs$. We will show that $\abstransfer(s^\#)(l)$ and $\abstransfer(\abstransfer(s^\#))(l)$ are store-compatible. We match on the cases of $\abstransfer$.
    \begin{itemize}
        \item If $g(l)=\entry$, then the output store is given by $\absentry$, which is fixed, so the goal holds.
        \item If $g(l)=\assign(l',x,e)$, then notice that $s^\#(l')$ and $\abstransfer(s^\#)(l')$ are store-compatible by assumption. The output store of $\absassign$ depends only on the store at the predecessor location, so $\abstransfer(s^\#)(l)$ and $\abstransfer(\abstransfer(s^\#))(l)$ are store-compatible.
        \item If $g(l)=\guard(l',c,e)$, then $\abstransfer(s^\#)(l)$ and $\abstransfer(\abstransfer(s^\#))(l)$ are trivially store-compatible ($\abstransfer$ preserves the store at $l$).
        \item If $g(l)=\join(l',l'')$, then the output of $\absjoin$ is either $\bot$ or the output store is unique to $l$, so the goal holds.
    \end{itemize}
    In all cases, we show that $\abstransfer(s^\#)(l)$ and $\abstransfer(\abstransfer(s^\#))(l)$ are store-compatible.
\end{proof}

\begin{lemma}[$\abstransfer_{\eqsat}$ Preserves Store-Compatibility]
\label{lemma:abstransfer_eqsat_preserves_store_compatibility}
    Let $s^\#\in\flowdomain$. If $s^\#$ and $\abstransfer_{\eqsat}(s^\#)$ are store-compatible, then $\abstransfer_{\eqsat}(s^\#)$ and $\abstransfer_{\eqsat}(\abstransfer_{\eqsat}(s^\#))$ are store-compatible.
\end{lemma}

\begin{proof}
    By \autoref{lemma:abstransfer_preserves_store_compatibility} and $\abstransfer_{\eqsat}$ producing the same variable mapping as $\abstransfer$.
\end{proof}

\subsection{Over-Approximating Dominance}

Next, we use monotonicity to show a surprising result---we can over-approximate the domination domain with the CSV domain.

\begin{definition}
    $\gamma_D\in(\flowdomain)\rightarrow(\domdomain)$ relates our abstract domain to dominance:
    \begin{gather*}
        \gamma_D(s^\#)(l)\triangleq\{l_D\ |\ l_D\in\locs, s^\#(l)\derives s^\#(l_D)\}\\
    \end{gather*}
\end{definition}

Intuitively, $\gamma_D$ computes the dominators of $l$ by checking which locations have constraints that are derivable from the constraints at $l$.

\begin{lemma}
\label{lemma:dominance_base_case}
    $\gamma_D([l\in\locs\mapsto\bot])=[l\in\locs\mapsto\locs]$.
\end{lemma}

\begin{proof}
    By definition of $\gamma_D$.
\end{proof}

\begin{lemma}
\label{lemma:dominance_induction}
    For all $s^\#\in\flowdomain$, if $s^\#\derives\abstransfer(s^\#)$, then $\transfer^D(\gamma_D(s^\#))\subseteq\gamma_D(\abstransfer(s^\#))$.
\end{lemma}

\begin{proof}
    Fix an arbitrary $l\in\locs$. We will show that $\transfer^D(\gamma_D(s^\#))(l)\subseteq\gamma_D(\abstransfer(s^\#))(l)$. We match on the cases of $\abstransfer$:
    \begin{itemize}
        \item If $g(l)=\entry$, then $\transfer^D(\gamma_D(s^\#))(l)=\{l\}$, and $\forall s^\#\in\flowdomain,\gamma_D(s^\#)(l) \supseteq \{l\}$.
        \item If $g(l)=\assign(l', x, e)$, then $\transfer^D(\gamma_D(s^\#))(l)=\gamma_D(s^\#)(l')\cup\{l\}=\{l_D\ |\ l_D\in\locs, s^\#(l')\derives s^\#(l_D)\}\cup\{l\}$. By definition, $\gamma_D(\abstransfer(s^\#))(l)=\{l_D\ |\ l_D\in\locs, \abstransfer(s^\#)(l)\derives\abstransfer(s^\#)(l_D)\}$. By the definition of $\absassign$, we have that $\abstransfer(s^\#)(l)\derives s^\#(l')$, and by assumption, we have that $s^\#(l_D)\derives\abstransfer(s^\#)(l_D)$, and $l\in\gamma_D(\abstransfer(s^\#))(l)$, so $\transfer^D(\gamma_D(s^\#))(l)\subseteq\gamma_D(\abstransfer(s^\#))(l)$.
        \item If $g(l)=\guard(l',c,e)$, then the goal follows by similar logic as with the $\assign$ case.
        \item If $g(l)=\join(l',l'')$, then $\transfer^D(\gamma_D(s^\#))(l)=(\gamma_D(s^\#)(l')\cap\gamma_D(s^\#)(l''))\cup\{l\}=\{l_D\ |\ l_D\in\locs, s^\#(l')\derives s^\#(l_D)\wedge s^\#(l'')\derives s^\#(l_D)\}\cup\{l\}$. By definition, $\gamma_D(\abstransfer(s^\#))(l)=\{l_D\ |\ l_D\in\locs,\abstransfer(s^\#)(l)\derives\abstransfer(s^\#)(l_D)\}$. By the definition of $\absjoin$, we have for all $l'''\in\locs$, if $s^\#(l')\derives s^\#(l''')$ and $s^\#(l'')\derives s^\#(l''')$, then $\abstransfer(s^\#)(l)\derives s^\#(l''')$. By assumption, we have that $s^\#(l_D)\derives\abstransfer(s^\#)(l_D)$. Finally, $l\in\gamma_D(\abstransfer(s^\#))(l)$, so $\transfer^D(\gamma_D(s^\#))(l)\subseteq\gamma_D(\abstransfer(s^\#))(l)$.
    \end{itemize}
    In all cases, we show that $\transfer^D(\gamma_D(s^\#))(l)\subseteq\gamma_D(\abstransfer(s^\#))(l)$.
\end{proof}

\begin{lemma}
\label{lemma:abstract_overapprox_dominance_stepwise}
    Let $\abstransfer_0\triangleq[l\in\locs\mapsto\bot]$, $\abstransfer_{n+1}\triangleq\abstransfer(\abstransfer_n)$, $\transfer^D_0\triangleq[l\in\locs\mapsto\locs]$, and $\transfer^D_{n+1}\triangleq\transfer^D(\transfer^D_{n})$. Then, $\forall n\in\mathbb{N}, \transfer^D_n \subseteq \gamma_D(\abstransfer_n)$.
\end{lemma}

\begin{proof}
First, note that for all $n\in\mathbb{N}$, $\abstransfer_n$ and $\abstransfer_{n+1}$ are store-compatible. This can be seen by induction, where in the base case $\abstransfer_0$ and $\abstransfer_1$ are store-compatible trivially (by definition of $\abstransfer_0$), and the inductive case uses \autoref{lemma:abstransfer_preserves_store_compatibility}. Second, note that for all $n\in\mathbb{N}$, $\abstransfer_n \derives \abstransfer_{n+1}$. This can be seen by induction, where in the base case $\abstransfer_0\derives\abstransfer_1$ trivially (by definition of $\abstransfer_0$), and the inductive case uses \autoref{lemma:monotonicity_abstransfer}.
Then, the goal can be shown by induction, where the base case uses \autoref{lemma:dominance_base_case} and the inductive case uses \autoref{lemma:dominance_induction}.
\end{proof}

\begin{lemma}
\label{lemma:abstract_overapprox_dominance}
    $\forall n\in\mathbb{N}$, $\text{gfp}(\transfer^D)\subseteq\gamma_D(\abstransfer_n)$.
\end{lemma}

\begin{proof}
By \autoref{lemma:abstract_overapprox_dominance_stepwise} and that $\text{gfp}(\transfer^D)\subseteq\transfer^D_n$ (since the dominance domain is a complete finite-height lattice where $\transfer^D_0$ is the top element).
\end{proof}

\begin{theorem}
\label{theorem:dominance_property}
    $\forall n\in\mathbb{N}, l,l_D\in\locs, l_D\in\text{dom}(l) \implies \abstransfer_n(l)\derives\abstransfer_n(l_D)$.
\end{theorem}

\begin{proof}
    If $l_D\in\text{dom}(l)$, then $l_D\in\gamma_D(\abstransfer_n)(l)$ by \autoref{lemma:abstract_overapprox_dominance} and $\abstransfer_n(l)\derives\abstransfer_n(l_D)$ by the definition of $\gamma_D$.
\end{proof}

\autoref{theorem:dominance_property} is our main dominance-related result. It says that at each step of our analysis, the constraints at dominated points are refinements of the constraints at dominating points. Thus, when visiting a location, we can clone the constraints from any dominating location (though cloning the constraints from the immediate dominator will be the most precise). The same applies for $\abstransfer_{\eqsat}$:

\begin{lemma}
\label{lemma:dominance_induction_eqsat}
    For all $s^\#\in\flowdomain$, if $s^\#\derives{\abstransfer_{\eqsat}}(s^\#)$, then $\transfer^D(\gamma_D(s^\#))\subseteq\gamma_D({\abstransfer_{\eqsat}}(s^\#))$.
\end{lemma}

\begin{proof}
    By definition of $\abstransfer_{\eqsat}$, \autoref{lemma:dominance_induction}, and monotonicity of $\eqsat$.
\end{proof}

\begin{lemma}
\label{lemma:abstract_eqsat_overapprox_dominance_stepwise}
    Let ${\abstransfer_{\eqsat}}_0\triangleq[l\in\locs\mapsto\bot]$, ${\abstransfer_{\eqsat}}_{n+1}\triangleq{\abstransfer_{\eqsat}}({\abstransfer_{\eqsat}}_n)$, $\transfer^D_0\triangleq[l\in\locs\mapsto\locs]$, and $\transfer^D_{n+1}\triangleq\transfer^D(\transfer^D_{n})$. Then, $\forall n\in\mathbb{N}, \transfer^D_n \subseteq \gamma_D({\abstransfer_{\eqsat}}_n)$.
\end{lemma}

\begin{proof}
    By the same logic as for \autoref{lemma:abstract_overapprox_dominance_stepwise}, but using \autoref{lemma:abstransfer_eqsat_preserves_store_compatibility}, \autoref{lemma:monotonicity_abstransfer_eqsat}, and \autoref{lemma:dominance_induction_eqsat}.
\end{proof}

\begin{lemma}
\label{lemma:abstract_eqsat_overapprox_dominance}
    $\forall n\in\mathbb{N}$, $\text{gfp}(\transfer^D)\subseteq\gamma_D({\abstransfer_{\eqsat}}_n)$.
\end{lemma}

\begin{proof}
    By the same logic as for \autoref{lemma:abstract_overapprox_dominance}, but using \autoref{lemma:abstract_eqsat_overapprox_dominance_stepwise}.
\end{proof}

\begin{theorem}
\label{theorem:dominance_property_eqsat}
    $\forall n\in\mathbb{N}, l,l_D\in\locs, l_D\in\text{dom}(l) \implies {\abstransfer_{\eqsat}}_n(l)\derives{\abstransfer_{\eqsat}}_n(l_D)$.
\end{theorem}

\begin{proof}
    By using the same logic as for \autoref{theorem:dominance_property}, but using \autoref{lemma:abstract_eqsat_overapprox_dominance}.
\end{proof}

\section{Analysis Results on Example Programs}
\label{sec:results_on_example_programs}

\autoref{fig:example1_analysis} and \autoref{fig:example2_analysis} 
 show the analysis results for the example programs in 
 \autoref{fig:example1} and \autoref{fig:example2}, respectively, in the same style as \autoref{fig:running_example}.

\begin{figure}[htbp]
    \centering
    \hspace{20pt}
    \begin{subfigure}[c]{0.4\textwidth}
    \centering
    \begin{lstlisting}[language=Rust,escapechar=|]
let x = y;
while x != 42 {
    // Always false
    if x - y != 0 {
    } else {
        x = x + 1;
    }
    y = y + 1;
}
// Deduced: y == 42\end{lstlisting}
    \caption{The program of \autoref{fig:example1}.}
    \label{fig:example1_imp}
    \end{subfigure}
    \hfill
    \begin{subfigure}[c]{0.5\textwidth}
    \centering
    \begin{tikzpicture}
        \graph[no placement, nodes={draw,thick}] {
            l0[as=$\entry$,at={(0,0)},label={[yshift=-6pt]right:\loc{0}}];
            l1[as={$x:=y$},at={(0,-0.75)},label={[yshift=-6pt]right:\loc{1}}];
            l2[as=$\join$,at={(0,-1.5)},label={[yshift=-6pt]right:\loc{2}}];
            l3[as=$\guard\ x\ne42$,at={(0,-2.25)},label={[yshift=-6pt]right:\loc{3}}];
            l4[as=$\guard\ \text{not}\ x-y\ne0$,at={(3.5,-2.25)},label={[yshift=-6pt]right:\loc{4}}];
            l5[as={$x:=x+1$},at={(3.5,-3)},label={[yshift=-6pt]right:\loc{5}}];
            l6[as=$\guard\ x-y\ne0$,at={(0,-3)},label={[yshift=-6pt]right:\loc{6}}];
            l7[as=$\join$,at={(0,-3.75)},label={[yshift=-6pt]right:\loc{7}}];
            l8[as={$y:=y+1$},at={(0,-4.5)},label={[yshift=-6pt]right:\loc{8}}];
            l9[as=$\guard\ \text{not}\ x\ne42$,at={(3.5,-1.5)},label={[yshift=-6pt]right:\loc{9}}];

            l0->[thick]l1;
            l1->[thick]l2;
            l4->[thick]l5;
            l6->[thick]l7;
            l7->[thick]l8;
        };
        \draw[->,thick] (l2.south -| l3) -- (l3);
        \draw[->,thick] (l3) -- (l4);
        \draw[->,thick] (l3) -- (l6);
        \draw[->,thick,rounded corners] (l5.south) |- (l7.east);
        \path (l8.west) ++(-0.7,0) coordinate (back);
        \draw[->,thick,rounded corners] (l8.west) -- (l8.west -| back) |- (l2.west);
        \draw[->,thick,rounded corners] (l2.east) -- (l9.west);
    \end{tikzpicture}
    \caption{The control flow graph from \autoref{fig:example1}.}
    \label{fig:example1_cfg}
    \end{subfigure}

    \begin{subfigure}[c]{\textwidth}
    \centering
    \[
    \renewcommand{\wedge}{\quad}
    \begin{array}{@{}l@{\quad}l@{\quad}l@{}}
        l & \sigma^\#(l) & \phi(l),
         \text{ as a conjunction separated by space for clarity}
         \\
        \midrule
        \loc{0} & [x\mapsto \sval{0}, y\mapsto \sval{1}]
            & \sval{0}=\svar{x}{0}\wedge\sval{1}=\svar{y}{0} \\
        \loc{1} & \sigma^\#(\loc{0})[x\mapsto \sval{1}]
            & \phi(\loc{0}) \\
        \loc{2} & [x\mapsto \sval{2},y\mapsto \sval{3}]
            & \phi(\loc{1})\wedge\sval{2}=\svar{x}{2}\wedge\sval{3}=\svar{y}{2}\wedge\sval{2}=\sval{3} \\
        \loc{3} & \sigma^\#(\loc{2})
            & \phi(\loc{2})\wedge\sval{4}=42\wedge\sval{5}=(\sval{2}\ne\sval{4})\wedge\sval{6}=\text{True}\wedge\sval{5}=\sval{6} \\
        \loc{4} & \sigma^\#(\loc{3})
            & \phi(\loc{3})\wedge\sval{7}=\sval{2}-\sval{3}\wedge\sval{8}=0\wedge\sval{9}=(\sval{7}\ne\sval{8})\wedge\sval{10}=\text{False} \\
            & & \phantom{\phi(\loc{3})}\wedge\sval{9}=\sval{10}\wedge\derived{\sval{7}=\sval{8}} \\
        \loc{5} & \sigma^\#(\loc{4})[x\mapsto \sval{12}]
            & \phi(\loc{4})\wedge\sval{11}=1\wedge\sval{12}=\sval{2}+\sval{11} \\
        \loc{6} & \multicolumn{2}{@{}l@{}}{\derived{s^\#(\loc{6})}=\bot} \\
        \loc{7} & [x\mapsto \sval{13},y\mapsto \sval{14}]
            & \phi(\loc{5})\wedge\sval{13}=\svar{x}{7}\wedge\sval{14}=\svar{y}{7}\wedge\sval{12}=\sval{13}\wedge\sval{3}=\sval{14} \\
        \loc{8} & \sigma^\#(\loc{7})[y\mapsto \sval{15}]
            & \phi(\loc{7})\wedge\sval{15}=\sval{14}+\sval{11}\wedge\derived{\sval{13}=\sval{15}} \\
        \loc{9} & \sigma^\#(\loc{2})
            & \phi(\loc{2})\wedge\sval{4}=42\wedge\sval{5}=(\sval{2}\ne\sval{4})\wedge\sval{10}=\text{False}\wedge\sval{5}=\sval{10} \\
            & & \phantom{\phi(\loc{2})}\wedge\derived{\sval{2}=\sval{4}}\wedge\derived{\sval{3}=\sval{4}}
    \end{array}
    \]
    \caption{$s^\#$ is the flow-sensitive analysis and $(\sigma^\#(l), \phi(l))\triangleq s^\#(l)$ (when $s^\#(l)\ne\bot$), using rewrites $v-v\rightarrow 0$ and $v\ne v\rightarrow \text{False}$. The shaded constraints, and $s^\#(\loc{6})$, are direct results from the local decreasing iteration of equality saturation.}
    \label{fig:example1_domain}
    \end{subfigure}
    \caption{
        Analysis of the first example program (\autoref{fig:example1}). 
This program increments $x$ and $y$ until $x=42$. The goal is to determine that $y=42$ after the loop exits. This example requires optimistic reasoning because the increment to $x$ is conditioned on $x-y\ne0$ being false (which is the loop invariant we want to prove), rewriting to simplify the branch conditions given $\svar{x}{2}=\svar{y}{2}$, and flow-sensitive reasoning to use the condition at $\loc{9}$ to find $y=x=42$. In our analysis, we represent the fact that $x=y$ by equating the symbolic variables $\svar{x}{2}$ and $\svar{y}{2}$ at $\loc{2}$ ($s^\#(\loc{2})$ contains the constraints $\sval{2}=\svar{x}{2}$, $\sval{3}=\svar{y}{2}$, and $\sval{2}=\sval{3}$). On the first visit of $\loc{2}$ (when $s^\#(\loc{8})=\bot$), we generate the constraint $\sval{2}=\sval{3}$ because $s^\#(\loc{1})$ maps $x$ and $y$ both to $\sval{1}$ (where $\sval{1}=\svar{y}{0}$). When visiting $\loc{6}$, we will have the constraints $\sval{6}=\text{True}$, $\sval{7}=\sval{2}-\sval{3}$, $\sval{8}=0$, $\sval{9}=(\sval{7}\ne\sval{8})$, and $\sval{6}=\sval{9}$. Through the rewrite $v-v\rightarrow0$, we discover $\sval{7}=\sval{8}$, and through the rewrite $v\ne v\rightarrow \text{False}$, we have $\sval{10}=\text{False}$ and $\sval{9}=\sval{10}$. Via transitivity, we have $\sval{6}=\sval{10}$, which is a contradiction. Thus, $s^\#(\loc{6})=\bot$, and so $s^\#(\loc{7})$ will contain $\sval{11}=1$, $\sval{12}=\sval{2}+\sval{11}$, $\sval{13}=\svar{x}{7}$, $\sval{14}=\svar{y}{7}$, $\sval{12}=\sval{13}$, and $\sval{3}=\sval{14}$ (the last two constraints due to $s^\#(\loc{5})$ mapping $x$ to $\sval{12}$ and $y$ to $\sval{3}$ and $s^\#(\loc{6})=\bot$). When visiting $\loc{8}$, we add the constraints $\sval{15}=\sval{14}+\sval{11}$ due to the assignment and $\sval{13}=\sval{15}$ due to congruence. At this point, $s^\#(\loc{8})$ maps $x$ to $\sval{13}$ and $y$ to $\sval{15}$ and contains $\sval{13}=\sval{15}$, so when we visit $\loc{2}$ again, we will still add the constraint $\sval{2}=\sval{3}$. At $\loc{9}$, we add the constraints $\sval{4}=42$, $\sval{5}=(\sval{2}\ne\sval{4})$, $\sval{10}=\text{False}$, and $\sval{5}=\sval{10}$ from the guard condition. Through backwards reasoning, we can refine $s^\#(\loc{9})$ to contain $\sval{2}=\sval{4}$ and $\sval{3}=\sval{4}$ (the latter via $\sval{2}=\sval{3}$ which is inherited from $s^\#(\loc{2})$)---since $s^\#(\loc{9})$ maps $y$ to $\sval{3}$, we've shown that $y=42$ at $\loc{9}$.
    }
    \label{fig:example1_analysis}
\end{figure}

\begin{figure}[htbp]
    \centering
    \hspace{20pt}
    \begin{subfigure}[c]{0.4\textwidth}
    \centering
    \begin{lstlisting}[language=Rust,escapechar=|]
let p = x + y;
let t = 2 * x;
let z;
if x != y {
    z = p;
} else {
    z = t;
}
// Deduced: z == p\end{lstlisting}
    \caption{The program of \autoref{fig:example2}.}
    \label{fig:example2_imp}
    \end{subfigure}
    \hfill
    \begin{subfigure}[c]{0.5\textwidth}
    \centering
    \begin{tikzpicture}
        \graph[no placement, nodes={draw,thick}] {
            l0[as=$\entry$,at={(0,0)},label={[yshift=-6pt]right:\loc{0}}];
            l1[as={$p:=x+y$},at={(0,-0.75)},label={[yshift=-6pt]right:\loc{1}}];
            l2[as={$t:=2*x$},at={(0,-1.5)},label={[yshift=-6pt]right:\loc{2}}];
            l3[as=$\guard\ \text{not}\ x\ne y$,at={(-1.5,-2.25)},label={[yshift=-6pt]right:\loc{3}}];
            l5[as=$\guard\ x\ne y$,at={(1.5,-2.25)},label={[yshift=-6pt]right:\loc{5}}];
            l4[as={$z:=t$},at={(-1.5,-3)},label={[yshift=-6pt]right:\loc{4}}];
            l6[as={$z:=p$},at={(1.5,-3)},label={[yshift=-6pt]right:\loc{6}}];
            l7[as=$\join$,at={(0,-3.75)},label={[yshift=-6pt]right:\loc{7}}];

            l0->[thick]l1;
            l1->[thick]l2;
        };
        \draw[->,thick,rounded corners] (l2) -| (l3);
        \draw[->,thick,rounded corners] (l2) -| (l5);
        \draw[->,thick] (l3.south -| l4) -- (l4);
        \draw[->,thick] (l5.south -| l6) -- (l6);
        \draw[->,thick,rounded corners] (l4.south) |- (l7.west);
        \draw[->,thick,rounded corners] (l6.south) |- (l7.east);
    \end{tikzpicture}
    \caption{The control flow graph from \autoref{fig:example2}.}
    \label{fig:example2_cfg}
    \end{subfigure}

    \begin{subfigure}[c]{\textwidth}
    \centering
    \[
    \renewcommand{\wedge}{\quad}
    \begin{array}{@{}l@{\quad}l@{\quad}l@{}}
        l & \sigma^\#(l) & \phi(l),
         \text{ as a conjunction separated by space for clarity}
         \\
        \midrule
        \loc{0} & [x\mapsto \sval{0}, y\mapsto \sval{1},
            & \sval{0}=\svar{x}{0}\wedge\sval{1}=\svar{y}{0}\wedge\sval{2}=\svar{p}{0}\wedge\sval{3}=\svar{t}{0}\wedge\sval{4}=\svar{z}{0} \\
            & \phantom{[}p\mapsto \sval{2}, t\mapsto \sval{3}, z\mapsto \sval{4}] & \\
        \loc{1} & \sigma^\#(\loc{0})[p\mapsto \sval{5}]
            & \phi(\loc{0})\wedge\sval{5}=\sval{0}+\sval{1} \\
        \loc{2} & \sigma^\#(\loc{1})[t\mapsto \sval{7}]
            & \phi(\loc{1})\wedge\sval{6}=2\wedge\sval{7}=\sval{6}*\sval{0}\wedge\derived{\sval{8}=\sval{0}+\sval{0}}\wedge\derived{\sval{7}=\sval{8}} \\
        \loc{3} & \sigma^\#(\loc{2})
            & \phi(\loc{2})\wedge\sval{9}=(\sval{0}\ne\sval{1})\wedge\sval{10}=\text{False}\wedge\sval{9}=\sval{10} \\
            & & \phantom{\phi(\loc{2})}\wedge\derived{\sval{0}=\sval{1}}\wedge\derived{\sval{5}=\sval{8}}\wedge\derived{\sval{5}=\sval{7}} \\
        \loc{4} & \sigma^\#(\loc{3})[z\mapsto \sval{7}]
            & \phi(\loc{3}) \\
        \loc{5} & \sigma^\#(\loc{2})
            & \phi(\loc{2})\wedge\sval{9}=(\sval{0}\ne\sval{1})\wedge\sval{11}=\text{True}\wedge\sval{9}=\sval{11} \\
        \loc{6} & \sigma^\#(\loc{5})[z\mapsto \sval{5}]
            & \phi(\loc{5}) \\
        \loc{7} & [x\mapsto \sval{12}, y\mapsto \sval{13},
            & \phi(\loc{2})\wedge\sval{12}=\svar{x}{7}\wedge\sval{13}=\svar{y}{7}\wedge\sval{14}=\svar{p}{7}\wedge\sval{15}=\svar{t}{7}\wedge\sval{16}=\svar{z}{7} \\
            & \phantom{[}p\mapsto \sval{14}, t\mapsto \sval{15}, z\mapsto \sval{16}] & \phantom{\phi(\loc{2})}\wedge\sval{0}=\sval{12}\wedge\sval{1}=\sval{13}\wedge\sval{5}=\sval{14}\wedge\sval{7}=\sval{15}\wedge\sval{5}=\sval{16}
    \end{array}
    \]
    \caption{$s^\#$ is the flow-sensitive analysis and $(\sigma^\#(l), \phi(l))\triangleq s^\#(l)$ (when $s^\#(l)\ne\bot$), using the rewrite $2*v\rightarrow v+v$. The shaded constraints are direct results from the local decreasing iteration of equality saturation.}
    \label{fig:example2_domain}
    \end{subfigure}
    \caption{
        Analysis of the second example program (\autoref{fig:example2}).
This program computes $x+y$ in two ways, the first directly and the second by computing $2*x$ when $x=y$. The goal is to show that these two ways are equal and to determine that $z=x+y$ at $\loc{7}$. This example requires rewriting to show that $2*x=x+x$ and flow-sensitive reasoning to show $x+x=x+y$ at $\loc{3}$. After visiting $\loc{2}$, we have that $s^\#(\loc{2})$ maps $p$ to $\sval{5}$ and $t$ to $\sval{7}$ and contains $\sval{0}=\svar{x}{0}$, $\sval{1}=\svar{y}{0}$, $\sval{2}=\svar{p}{0}$, $\sval{3}=\svar{t}{0}$, $\sval{4}=\svar{z}{0}$, $\sval{5}=\sval{0}+\sval{1}$, $\sval{6}=2$, $\sval{7}=\sval{6}*\sval{0}$, $\sval{8}=\sval{0}+\sval{0}$, and $\sval{7}=\sval{8}$ (the latter two come from the rewrite $2*v\rightarrow v+v$). When visiting $\loc{3}$, we add the constraints $\sval{9}=(\sval{0}\ne\sval{1})$, $\sval{10}=\text{False}$, and $\sval{9}=\sval{10}$. Through backwards reasoning, we can refine $s^\#(\loc{3})$ to contain the constraint $\sval{0}=\sval{1}$ and through congruence the constraints $\sval{5}=\sval{8}$ and $\sval{5}=\sval{7}$. Note that this congruence reasoning depends on the assumption from the guard condition, so this example requires storing equalities between symbolic values in a flow-sensitive manner. After visiting $\loc{4}$, we see that $s^\#(\loc{4})$ maps $z$ to $\sval{7}$ and contains $\sval{5}=\sval{7}$. After visiting $\loc{6}$, we see that $s^\#(\loc{6})$ maps $z$ to $\sval{5}$ directly. Thus, when visiting $\loc{7}$, we see that $z$ is mapped to values equivalent to $\sval{5}$ in $\loc{4}$ and $\loc{6}$, so we add the constraints $\sval{16}=\svar{z}{7}$ and $\sval{16}=\sval{5}$ and map $z$ into $\sval{16}$ (similarly, $x$, $y$, $p$, and $t$ are mapped into $\sval{12}$, $\sval{13}$, $\sval{14}$, and $\sval{15}$, which are equated with $\sval{0}$, $\sval{1}$, $\sval{5}$, and $\sval{7}$), which shows $z=\svar{x}{0}+\svar{y}{0}$ at $\loc{7}$.
        }
    \label{fig:example2_analysis}
\end{figure}

\end{document}